\pdfoutput=1
\documentclass[sigconf,nonacm,screen]{acmart}

\usepackage{subcaption}
\usepackage{tabularx}
\usepackage[linesnumbered,ruled,vlined]{algorithm2e}
\usepackage{tikz}
\usetikzlibrary{arrows.meta, positioning, shapes.geometric}
\SetKwProg{Fn}{Function}{}{}
\SetAlFnt{\small}

\SetCommentSty{myCommentSty}
\SetFuncArgSty{texttt}
\SetArgSty{texttt}

\DontPrintSemicolon

\newcommand{\repourl}{https://github.com/tdortman/cuDDL/}

\setcopyright{none}

\begin{document}
\title{When Does a GPU Shorten All-Pairs Genome Comparison? End-to-End Modelling and Scaling with cuDDL}

\author{Tim Dortmann}
\orcid{0009-0008-5497-5811}
\affiliation{
  \institution{Johannes Gutenberg University}
  \city{Mainz}
  \country{Germany}
}
\email{dortmann@uni-mainz.de}

\author{Markus Vieth}
\orcid{0000-0002-7281-3364}
\affiliation{
  \institution{Johannes Gutenberg University}
  \city{Mainz}
  \country{Germany}
}
\email{vieth@uni-mainz.de}

\author{Bertil Schmidt}
\orcid{0000-0003-2597-8331}
\affiliation{
  \institution{Johannes Gutenberg University}
  \city{Mainz}
  \country{Germany}
}
\email{bertil.schmidt@uni-mainz.de}

\begin{abstract}
    A GPU shortens all-pairs genome comparison only when it accelerates stages on the end-to-end critical path. At hundreds of thousands of microbial genomes, the largest stage is $O(N)$ gzip inflation, $O(N^{2})$ comparison, or $O(N^{2})$ durable writes. When CPU and GPU comparators both saturate the drive, GPU compute saves no search time, though faster ingest still cuts wall time.
    We present \emph{cuDDL}, an open-source C++20/CUDA library for 16-bit DynamicDemiLog (DDL) sketching, bit-sliced comparison, indexing, and multi-GPU I/O, evaluated on an RTX~5090 workstation, a GH200, and A100 cluster nodes. We report three findings.
    \textbf{(1) Model overlap before optimizing kernels.} A zero-parameter overlap model calibrated from isolated 100k and storage tests predicts extrapolated local-storage GPU runs within 2.5\% total error inside its upfront validity domain, and predicts our matched CPU port within 2\% end to end. Upfront checks flag non-interleaved tmpfs and shared Lustre before a run starts (8.4\% unfiltered error across all 45 GPU workloads).
    \textbf{(2) Shrink output before buying GPU time.} On a 1.2--1.5\,GB/s NVMe drive, 72- and 128-core CPUs running our bit-sliced comparator tie the GPU on dense search and write, though faster GPU ingest still shortens the 72-core run 1.3$\times$. Zero-suppressed sparse bitmaps halve warm durable runtime. With sparse output, 128 cores still saturate the drive and match the GPU end to end, while 72 cores fall 1.7$\times$ behind, and the GPU leads 4--6$\times$ in resident search on a workstation whose drive cache absorbs compact output.
    \textbf{(3) Bit-slice for compare-bound work.} An LSB-first bit-sliced comparator runs 1.1--1.2$\times$ faster than MSB-first bit-slicing, which itself runs 5--6$\times$ faster than row-major 16-bit kernels.
\end{abstract}




\maketitle

\section{Introduction}
\label{sec:intro}

Public microbial archives such as NCBI RefSeq~\cite{refseq} and GTDB~\cite{gtdb} hold hundreds of thousands of bacterial assemblies and keep growing~\cite{stephens2015bigdata, katz2022sra, schmidt2017next}.
Routine workflows rely on pairwise comparison. GTDB clusters assemblies by average nucleotide identity (ANI, the fraction of matching bases across aligned DNA), and dereplication removes redundant genomes before indexing. PopPUNK~\cite{poppunk} builds population graphs, and metagenomic screening checks contigs and plasmids against reference chromosomes.
At $N = 100{,}000$ genomes, all-pairs comparison evaluates $\binom{N}{2} \approx 5 \times 10^{9}$ pairs, and at $N = 400{,}000$ it evaluates $\approx 80$~billion pairs.
That scale puts aligners such as MUMmer4~\cite{mummer4} and mappers such as FastANI~\cite{fastani} out of reach, so production pipelines use alignment-free sketching~\cite{bindash, dashing, dashing2, dynamicdemilog, mash, rabbitsketch, simdsketch, sketchlib_rust, sourmash, sylph, branchwater}.

GPUs have accelerated read alignment~\cite{adept, logan, kallenborn2026accelign}, protein homology search~\cite{kallenborn2025gpu}, metagenomic classification~\cite{metacache-gpu}, and sketching~\cite{poppunk, hypergen}.
Published GPU sketchers~\cite{poppunk, hypergen} report sketch and distance speed but do not model the full path from gzip-compressed FASTA files to durable output on disk.
In practice, two limits outside GPU compute often govern wall time. At the $O(N)$ input boundary, inflating hundreds of gigabytes of gzip FASTA takes longer than GPU hashing. At the $O(N^{2})$ output boundary, writing 20--320\,GB of scores with \texttt{fsync} to one NVMe drive takes longer than computing them.
Kernel benchmarks do not answer a practical question. When does a GPU shorten the end-to-end run at all?
That question differs from asking which stage is largest. A storage-bound GPU run still beats a CPU that cannot fill the same drive, and faster GPU ingest shortens a run even when both fill it.

We present \emph{cuDDL}, an open-source C++20/CUDA library for DynamicDemiLog (DDL)~\cite{dynamicdemilog} sketching, indexed search, and distributed all-to-all comparison.\footnote{Source code: \url{\repourl}}
cuDDL is not a direct GPU port of BBTools DDL~\cite{dynamicdemilog}. It replaces DDL's 66-bin cardinality histograms, lookup tables, and row-major 16-bit scans (Section~\ref{sec:comparison}).
Fast CPU sketchers (\texttt{mash dist}, BinDash, SimdSketch, and \texttt{sketchlib.rust}) report Jaccard-based ANI by default, which loses accuracy when a short contig meets a full chromosome.
\texttt{mash screen}~\cite{mash_screen} handles containment separately, and NVIDIA's \texttt{cuCollections} (\texttt{cuco}) HLL++~\cite{cuCollections, hyperloglog++} estimates only cardinality.
At 4\,KiB per sketch, cuDDL stays close to BBTools DDL's accuracy for cardinality, containment, completeness, weighted $k$-mer identity (WKID), and ANI (Section~\ref{sec:eval:accuracy}).

This paper makes three contributions:
\begin{itemize}
    \item \textbf{Additive overlap model, validity checks, and CPU-vs.-GPU regime map (Sections~\ref{sec:pipeline} and~\ref{sec:eval:scaling}).} A zero-parameter model calibrated from isolated 100k and storage tests predicts both GPU and matched CPU pipelines across archive sizes and storage targets, locates where GPUs beat CPUs, and flags shared filesystems and NUMA cache reclaim before a run starts.

    \item \textbf{Compact encodings and matched GPU-vs.-CPU evaluation (Sections~\ref{sec:pipeline} and~\ref{sec:eval}).} Zero-suppressed sparse bitmaps (\texttt{sparse\_\allowbreak similarity}), lossless 4\,B combinatorial ranks (\texttt{ranked\_counts}), and thresholded graphs cut durable runtime up to 2.7$\times$. We compare against a matched SIMD/OpenMP CPU port sharing the same encodings and near-duplicate deltas across 60- to 128-core hosts.

    \item \textbf{LSB-first bit-sliced comparator (Section~\ref{sec:comparison}).} Applying the textbook LSB-first borrow chain~\cite{batcher1980, biham1997bitslice, rinfret2001bsi} to ordered 16-bit four-way classification drops MSB-first bit-slicing's guard mask~\cite{bitweaving, oneil1997variant}, cutting the inner loop from 2.5 compiled \texttt{LOP3.LUT} instructions per plane to two and scaling near-linearly to 8,192 buckets.
\end{itemize}

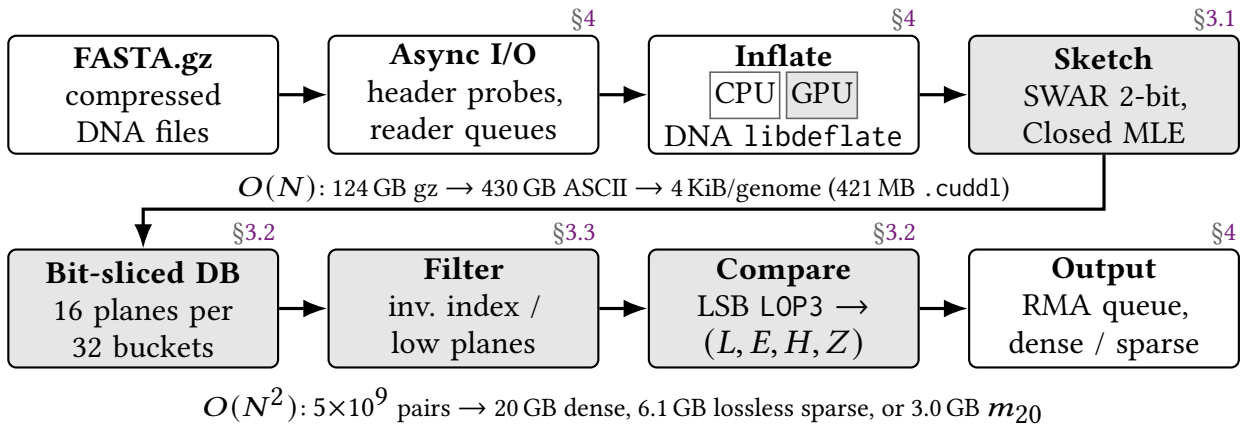
\begin{figure}[t]
    \centering
    \begin{tikzpicture}[
    font=\scriptsize, node distance=3.2mm,
    stage/.style={draw, rounded corners=1.5pt, align=center, minimum width=17.6mm,
        minimum height=7.8mm, inner sep=1.2pt, text width=17mm},
    gpu/.style={stage, fill=black!10},
    sec/.style={font=\tiny, text=black!60},
    flow/.style={-{Latex[length=1.6mm]}, semithick}]
    % One cell per inflate backend, shaded like the GPU stages when it runs on the GPU.
    \newcommand{\backend}[2]{{\setlength{\fboxsep}{0.7pt}\setlength{\fboxrule}{0.3pt}\fcolorbox{black!60}{#1}{\strut #2}}}
    \node[stage] (fa) {\textbf{FASTA.gz}\\compressed\\DNA files};
    \node[stage, right=of fa] (io) {\textbf{Async I/O}\\header probes,\\reader queues};
    \node[stage, right=of io] (inf) {\textbf{Inflate}\\\backend{white}{CPU}\,\backend{black!10}{GPU}\\DNA \texttt{libdeflate}};
    \node[gpu, right=of inf] (sk) {\textbf{Sketch}\\SWAR 2-bit,\\Closed MLE};
    \node[gpu, below=6.2mm of fa] (db) {\textbf{Bit-sliced DB}\\16 planes per\\32 buckets};
    \node[gpu, right=of db] (flt) {\textbf{Filter}\\inv.\ index /\\low planes};
    \node[gpu, right=of flt] (cmp) {\textbf{Compare}\\LSB \texttt{LOP3} $\to$\\$(L,E,H,Z)$};
    \node[stage, right=of cmp] (out) {\textbf{Output}\\RMA queue,\\dense / sparse};
    \foreach \n/\s in {io/{\ref{sec:pipeline}}, inf/{\ref{sec:pipeline}},
        sk/{\ref{sec:sketching}}, db/{\ref{sec:bitslicing}}, flt/{\ref{sec:indexing}},
        cmp/{\ref{sec:bitslicing}}, out/{\ref{sec:pipeline}}}
        \node[sec, anchor=south east, inner sep=0.5pt] at (\n.north east) {\S\s};
    \draw[flow] (fa) -- (io);
    \draw[flow] (io) -- (inf);
    \draw[flow] (inf) -- (sk);
    \draw[flow] (sk.south) -- ++(0,-3.6mm) -| node[pos=0.25, above, inner sep=1pt, font=\tiny] {$O(N)$: 124\,GB gz $\to$ 430\,GB ASCII $\to$ 4\,KiB/genome (421\,MB \texttt{.cuddl})} (db.north);
    \draw[flow] (db) -- (flt);
    \draw[flow] (flt) -- (cmp);
    \draw[flow] (cmp) -- (out);
    \path (db.south) -- node[font=\tiny, below=0.8mm, inner sep=1pt] {$O(N^{2})$: $5{\times}10^{9}$ pairs $\to$ 20\,GB dense, 6.1\,GB lossless sparse, or 3.0\,GB $m_{20}$} (out.south);
\end{tikzpicture}
    \caption{cuDDL pipeline with 100k bacterial RefSeq volumes. Top: one-time build from gzip FASTA into a reusable 421\,MB \texttt{.cuddl} file. Bottom: all-to-all search over the replicated bit-sliced database (GPU stages shaded).}
    \label{fig:overview}
    \Description{Two-row pipeline diagram of cuDDL. Row 1: compressed FASTA files (124 GB) are read via async I/O queues, inflated on CPU or GPU, and sketched on the GPU into 4 KiB sketches (421 MB total). Row 2: sketches form a bit-sliced database, pass through an inverted index or low-plane filter, run through LSB-first LOP3 comparisons, and write dense (20 GB), zero-suppressed sparse (6.1 GB), or thresholded (3.0 GB) results.}
\end{figure}

Figure~\ref{fig:overview} shows the pipeline. ``RefSeq'' denotes bacterial RefSeq assemblies throughout.

\section{Background and Related Work}
\label{sec:background}

\subsection{From DNA sequences to set sketches}
\label{sec:primer}

FASTA is a plain-text format that stores DNA sequences over the four-letter alphabet $\Sigma = \{\texttt{A}, \texttt{C}, \texttt{G}, \texttt{T}\}$ plus ambiguous codes such as \texttt{N}.
Bacterial genome assemblies span 1--10\,Mbp (megabase pairs, $10^{6}$ DNA characters) across chromosomes, assembled fragments (\emph{contigs}), and short circular DNA elements (\emph{plasmids}).
Because DNA is double-stranded, alignment-free tools extract $L - k + 1$ substrings of length $k$ (\emph{$k$-mers}) from a sequence of length $L$ and encode each $k$-mer and its reverse complement (\texttt{A}$\leftrightarrow$\texttt{T}, \texttt{C}$\leftrightarrow$\texttt{G}, reversed) at 2~bits per base.
For $k \le 32$, each pair maps to one \emph{canonical} 64-bit integer using BBTools' larger-canonical convention.
Under uniform single-base substitutions with average nucleotide identity (ANI) $p$, a $k$-mer survives with probability $p^{k}$, so a shared $k$-mer fraction $f$ gives $\text{ANI} \approx f^{1/k}$ ($0.99^{25} \approx 78\%$ at $k = 25$).

When two sequences differ sharply in length, such as a 50\,kbp (50,000-base) plasmid or contig compared against a 4\,Mbp chromosome, Jaccard similarity $|Q \cap R| / |Q \cup R|$ collapses toward zero.
In contrast, \emph{cardinality} ($|Q|$), \emph{containment} ($|Q \cap R| / |Q|$), \emph{completeness} ($\min(1, |Q|/|R|)$), and \emph{weighted $k$-mer identity} (WKID, $|Q \cap R| / \min(|Q|, |R|)$) remain informative, with $\text{ANI} = \text{WKID}^{1/k}$.

\textbf{One-permutation bucket sketching.}
Bucket sketching~\cite{li2012onepermutation, hyperloglog} routes hashed $k$-mer $h(x)$ to bucket $j = h(x) \bmod B$ (typically 2,048) and keeps summary bits of the bucket minimum.
HyperLogLog~\cite{hyperloglog} stores only leading-zero counts for cardinality, and 6-bit registers collide in $\approx 17\%$ of buckets between unrelated bacteria~\cite{dynamicdemilog}. Narrow $b$-bit one-permutation MinHash~\cite{li2010bbit, li2012onepermutation} discards leading-zero magnitude and loses cardinality, containment, and WKID.

\subsection{Genomic sketching tools and related work}
\label{sec:related}

\begin{table}[t]
    \centering
    \caption{Genome sketching tools at $B = 2{,}048$ (or default). BW: Branchwater, OPM: one-permutation MinHash, Inv.: inverted index (D dense, S sparse). \checkmark{} marks both WKID and ANI.}
    \label{tab:features}
    \scriptsize
    \renewcommand{\arraystretch}{0.95}
    \setlength{\tabcolsep}{0pt}
    \begin{tabular*}{\columnwidth}{@{\extracolsep{\fill}}llcccccc@{}}
        \toprule
        \textbf{Tool} & \textbf{Format} & \textbf{Size} & \textbf{Card.} & \textbf{Cont.} & \textbf{WKID/ANI} & \textbf{Idx.} & \textbf{GPU} \\
        \midrule
        Mash$^{\dagger}$ & Bottom-$s$ (64\,b) & 16\,KiB & \checkmark & -- & ANI & -- & -- \\
        sourmash/BW & FracMinHash & var. & \checkmark & \checkmark & ANI & Inv. & -- \\
        sylph & FracMH + ZIP & var. & -- & \checkmark & ANI & Inv. & -- \\
        GSearch & Prob/SuperMH & var. & -- & -- & ANI & HNSW & -- \\
        BinDash & OPM (14\,b) & 3.5\,KiB & -- & -- & ANI & -- & -- \\
        SimdSketch & Bucket MH (8\,b) & 2\,KiB & -- & -- & ANI & -- & -- \\
        \texttt{sketchlib.rust} & OPM (16\,b) & 4\,KiB & -- & -- & ANI & Inv.(top-$K$) & -- \\
        \texttt{pp-sketchlib} & OPM (14\,b) & 3.5\,KiB/$k$ & -- & -- & Core/acc. & -- & \checkmark \\
        Dashing~2 & SetSketch (64/16\,b) & 16\,KiB & \checkmark & \checkmark & \checkmark & LSH & -- \\
        RabbitSketch & FastKMV (64\,b) & 16\,KiB & \checkmark & \checkmark & \checkmark & CSR & -- \\
        HyperGen$^{\ddagger}$ & Hypervector & 2.3\,KiB & -- & -- & ANI & -- & \checkmark \\
        skani & Sparse $k$-mers & var. & -- & \checkmark & ANI & Inv. & -- \\
        \texttt{cuco} HLL++ & HLL++ (32\,b)$^{\S}$ & 8\,KiB & \checkmark & -- & -- & -- & \checkmark \\
        BBTools DDL & DDL ($e{+}m$\,b) & 4\,KiB & \checkmark & \checkmark & \checkmark & Inv. & -- \\
        \textbf{cuDDL (Ours)} & \textbf{DDL ($e{+}m$\,b)} & \textbf{4\,KiB} & \checkmark & \checkmark & \checkmark & Inv.(D,S) & \checkmark \\
        \bottomrule
    \end{tabular*}
    \par\smallskip\raggedright\scriptsize
    $^{\dagger}$Standard \texttt{mash dist}. Bottom-$s$ supports cardinality estimates, and \texttt{mash screen}~\cite{mash_screen} adds containment. $^{\ddagger}$CPU and GPU modes. $^{\S}$6-bit registers stored in 32-bit words.
\end{table}

Table~\ref{tab:features} summarises existing sketching tools.
On CPUs, Mash~\cite{mash} uses bottom-$s$ MinHash~\cite{minhash} (\texttt{mash screen}~\cite{mash_screen} adds containment), while BinDash~\cite{bindash}, SimdSketch~\cite{simdsketch}, and \texttt{sketchlib.\allowbreak rust}~\cite{sketchlib_rust} pack 8--16-bit bucket MinHash for SIMD Jaccard.
Sourmash~\cite{sourmash}, Branchwater~\cite{branchwater}, and sylph~\cite{sylph} use FracMinHash~\cite{fracminhash} for containment, and skani~\cite{skani} chains sparse seeds.
For indexed search, GSearch~\cite{gsearch}, RabbitSketch~\cite{rabbitsketch}, and Dashing and Dashing~2~\cite{dashing, dashing2, setsketch} add HNSW~\cite{hnsw}, CSR, or LSH indexes.

Prior GPU tools target metagenomic classification (MetaCache-GPU~\cite{metacache-gpu}), binary Hamming search (FAISS~\cite{faiss}), and binary Tanimoto popcount~\cite{haque2011anatomy}, not ordered 16-bit registers.
BitWeaving/V~\cite{bitweaving}, ByteSlice~\cite{byteslice}, and bit-sliced indexes~\cite{oneil1997variant} scan columns MSB-first for early exit, whereas bit-sliced arithmetic~\cite{rinfret2001bsi}, bit-serial SIMD~\cite{batcher1980}, and bit-sliced cryptography~\cite{biham1997bitslice} propagate carries LSB-first.
cuDDL applies the LSB-first borrow chain to two variable 16-bit registers for four-way bucket classification (Section~\ref{sec:comparison}).
For GPU genomic distance, \texttt{pp-\allowbreak sketchlib}~\cite{poppunk} computes BinDash core and accessory distances, HyperGen~\cite{hypergen} compares hypervectors, and NVIDIA's \texttt{cu\allowbreak Collections}~\cite{cuCollections} provides 32-bit HLL++~\cite{hyperloglog++} for cardinality alone.

\subsection{DynamicDemiLog register format}
\label{sec:ddl-bg}

DynamicDemiLog (DDL)~\cite{dynamicdemilog} combines HyperLogLog and MinHash into one 16-bit logarithmic score per bucket across $B = 2^{p}$ buckets.
For a canonical $k$-mer with 64-bit hash $h$ and bucket $j = h \bmod B$, DDL packs $e$ exponent bits from $\operatorname{clz}(h \lor 1)$ and $m = 16 - e$ inverted mantissa bits right after the leading $1$-bit.
Setting \mbox{$c_{\max} = \min(63 - m,\, 2^{e} - 1)$} gives
\begin{equation}
    \begin{aligned}
        c               & = \min(\operatorname{clz}(h \lor 1),\, c_{\max}), \quad s = (63 - m) - c, \\
        \text{score}(h) & = \max\!\left(1,\, (c \ll m) \lor \bigl(\text{mant}\oplus (2^{m}- 1)\bigr)\right),
    \end{aligned}
    \label{eq:ddl-score}
\end{equation}
where $\text{mant} = (h \gg s) \land (2^{m} - 1)$ when $\operatorname{clz}(h \lor 1) \le c_{\max}$, and $\text{mant} = 0$ otherwise.
Inverting the mantissa makes $\text{score}(h)$ non-increasing in $h$, while clamping $\text{score}(h) \ge 1$ reserves $0$ only for empty buckets.
Each bucket tracks its minimum hash with $\text{reg}[j] \gets \max(\text{reg}[j],\, \text{score}(h))$.
We default to $(5, 11)$ at $k = 25, B = 2{,}048$ (4\,KiB/sketch).

Comparing a query sketch $Q$ against a reference sketch $R$ classifies every bucket into \emph{lower} ($Q[j] < R[j]$), \emph{equal} ($Q[j] = R[j] > 0$), \emph{higher} ($Q[j] > R[j]$), or \emph{both-empty} ($Q[j] = R[j] = 0$), with counts $L + E + H + Z = B$.
In expectation, $(E, H, L)$ are proportional to $(|Q \cap R|, |Q \setminus R|, |R \setminus Q|)$:
\begin{equation}
    \begin{aligned}
        \text{Cont}(Q, R) & = \frac{E}{E + H}, \quad \text{Comp}(Q, R) = \min\!\left(1,\, \frac{E + H}{E + L}\right), \\
        \text{WKID}(Q, R) & = \frac{E}{\max(E + \min(L, H),\, 6)}, \quad \text{ANI}(Q, R) = \text{WKID}^{1/k}.
    \end{aligned}
    \label{eq:pairwise-metrics}
\end{equation}
The denominator floor of 6 (\texttt{minDivisor} in BBTools DDL) prevents sparse collisions from inflating similarity on nearly empty sketches.
Omitting BBTools' optional occurrence and guanine-cytosine (GC) fields keeps sketches at 4\,KiB and enables 32-bit \texttt{atomicMax} updates.

With 2,048 bins per leading-zero tier, the 11-bit mantissa holds accidental collisions on disjoint 4\,Mbp synthetic pairs to a mean of 0.19 buckets, versus $\approx 348$ for 6-bit HLL~\cite{dynamicdemilog}.
For equal-size full sketches, $E$ collisions give $\text{WKID} \approx 2E/(B + E)$, so one collision yields $\text{WKID} \approx 1/1{,}024$ (ANI $\approx 76\%$).
Sketch ANI below 80\% is indistinguishable from collision noise, whereas requiring at least $m_{\min} = 20$ equal buckets ($\text{WKID} \approx 0.019$, ANI $\approx 85\%$) filters it out.

\section{Sketching, Bit-Sliced Comparison, and Indexing}
\label{sec:comparison}

\subsection{GPU SWAR sketching and closed-form MLE}
\label{sec:sketching}

Transferring host-extracted 64-bit $k$-mers over PCIe takes 32$\times$ the bandwidth of 2-bit bases.
Our kernel instead reads host-packed 2-bit runs (split at \texttt{N}, 16 bases per word) or raw ASCII directly on the GPU.
Each CTA (thread block) loads a 2,048-window tile into shared memory. Its 260 32-bit cells (1,040\,B) each hold eight 2-bit bases and eight ambiguity flags. Beside it sits an 8\,KiB 32-bit \texttt{atomicMax} buffer $\text{reg}_{\text{CTA}}$.
Threads advance eight windows per step with branchless SWAR (SIMD within a register)~\cite{swar} shifts, hash valid canonical 25-mers with \texttt{splitmix64}~\cite{splitmix64}, and update $\text{reg}_{\text{CTA}}[j]$.
To limit atomic contention on large genomes, CTAs merge $\text{reg}_{\text{CTA}}$ into global $\text{reg}$ every few tiles.
Threads then drop any hash whose upper 32 bits exceed those of the smallest hash that scores $f = \min_{j} \text{reg}[j]$. Such a hash cannot raise any register, so this pruning is bitwise-exact.

\textbf{Branchless midpoint MLE cardinality.}
Let $V$ count vacant buckets ($s_j = 0$), and let $\text{shift}_j = 63 - m - (s_j \gg m)$.
Restoring each filled score $s_j$ to its hash-interval midpoint $d'_j = ((2^{m} \lor (\neg s_j \land (2^{m}-1))) \ll \text{shift}_j) + \lfloor 2^{\text{shift}_j - 1} \rfloor$ and applying the right-censored Poisson MLE~\cite{chen2007simple, exaloglog} gives a branch-free 32-bit float estimator:
\begin{equation}
    \hat{n}_{\text{MLE}} = \frac{B (B - V)}{V + 2^{-64}\sum_{j: s_j > 0} d'_{j}}.
    \label{eq:min-mle}
\end{equation}
Equation~\eqref{eq:min-mle} needs no histograms or lookup tables and agrees with exact interval MLE within a median relative difference of $2.1 \times 10^{-8}$ in 64-bit arithmetic and $2.1 \times 10^{-7}$ in 32-bit float. As $V \to B$ it matches Linear Counting~\cite{linear-counting} to first order in $(B - V)/B$.
All results report Equation~\eqref{eq:min-mle} uncapped, that is, without clamping the estimate to the number of inserted $k$-mers.

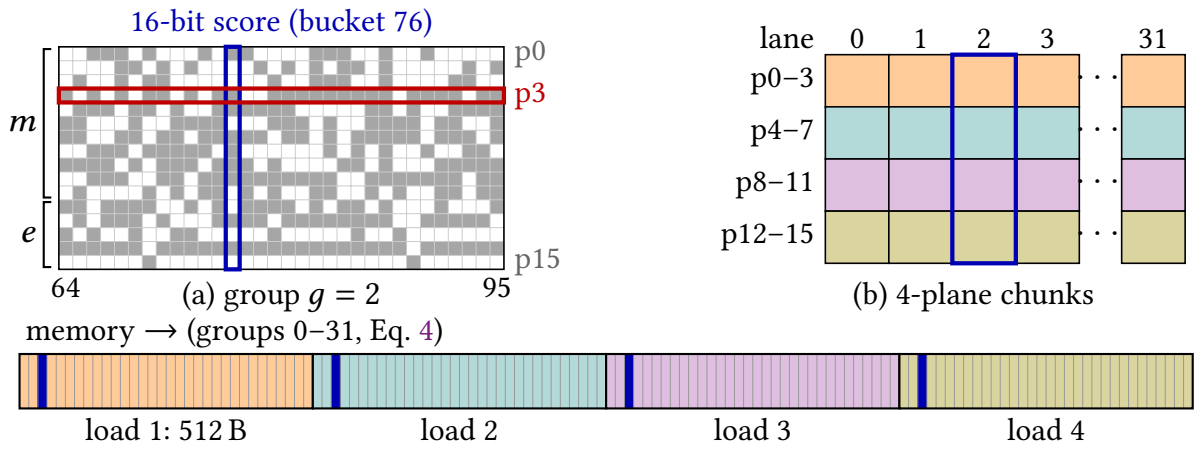
\begin{figure}[!b]
    \centering
    % Bits are the (5, 11) DDL scores of 32 buckets of a simulated 5M-k-mer genome at B = 2048.
\begin{tikzpicture}[x=1mm, y=1mm, font=\scriptsize]
    \def\cell{0.92}
    \colorlet{scorecol}{blue!70!black}
    \colorlet{planecol}{red!75!black}

    % (a) Group g = 2 (buckets 64-95): column = 16-bit score, row = one bit-plane word.
    \begin{scope}[xshift=3.8mm]
    \foreach \pl/\bits in {
        0/{0,0,1,1,1,0,1,0,0,0,1,0,1,1,0,0,0,0,1,1,1,0,0,1,0,0,1,0,0,0,0,0},
        1/{0,0,0,0,1,1,0,1,0,1,0,0,0,0,1,0,1,0,1,0,1,1,0,1,0,0,0,0,0,1,0,1},
        2/{0,1,0,0,1,0,1,1,0,0,0,0,0,0,0,1,0,0,1,1,1,0,0,1,0,0,0,0,1,1,0,0},
        3/{1,0,1,0,1,0,1,1,0,1,0,1,1,0,0,1,1,1,1,1,1,1,1,1,0,1,1,1,1,0,1,1},
        4/{0,1,1,1,0,1,1,0,1,0,0,1,1,1,1,1,1,0,0,0,0,0,1,1,0,1,0,0,1,1,1,1},
        5/{1,1,0,0,0,1,0,0,1,1,1,1,0,0,0,1,1,1,0,1,0,0,1,1,1,1,0,1,1,0,0,1},
        6/{1,1,0,0,1,1,0,1,1,0,1,1,1,1,1,0,1,1,0,1,0,1,1,1,1,1,0,1,1,1,0,1},
        7/{0,0,1,1,1,0,1,1,1,1,1,0,1,0,0,0,0,0,0,1,0,1,0,1,0,0,1,0,0,1,1,0},
        8/{1,1,1,1,0,1,0,1,1,1,0,1,1,1,0,1,0,0,0,0,1,1,0,1,0,0,0,1,1,1,1,1},
        9/{0,0,1,1,1,0,0,1,1,0,1,1,1,1,1,1,1,1,1,1,0,0,1,1,1,1,1,1,1,0,1,1},
        10/{0,1,0,0,0,0,1,0,1,0,1,1,0,1,0,1,0,0,1,1,0,0,1,0,1,0,0,1,1,0,1,1},
        11/{1,1,0,1,1,1,1,0,0,1,0,1,0,1,1,1,1,0,1,0,1,1,0,1,0,0,0,1,0,0,0,1},
        12/{0,1,0,1,1,1,0,1,0,0,0,1,1,1,1,0,1,1,1,1,1,1,1,1,0,0,1,1,1,1,1,0},
        13/{1,0,1,0,0,1,0,0,1,1,0,0,0,0,0,1,0,0,0,0,0,1,0,0,1,0,0,0,0,0,0,0},
        14/{1,1,1,1,1,1,0,1,1,1,1,1,1,1,1,1,1,1,1,1,1,1,1,1,1,0,1,1,1,1,1,1},
        15/{0,0,0,0,0,0,1,0,0,0,0,0,0,0,0,0,0,0,0,0,0,0,0,0,0,1,0,0,0,0,0,0}} {
        \foreach \v [count=\bk from 0] in \bits {
            \ifnum\v=1 \fill[black!35] (\bk*\cell, {(15 - \pl)*\cell}) rectangle ++(\cell, \cell); \fi
        }
    }
    \draw[black!20, line width=0.1pt, step=\cell] (0, 0) grid (32*\cell, 16*\cell);
    \draw[line width=0.3pt] (0, 0) rectangle (32*\cell, 16*\cell);
    \draw[scorecol, thick] (12*\cell, 0) rectangle ++(\cell, 16*\cell);
    \draw[planecol, thick] (0, 12*\cell) rectangle ++(32*\cell, \cell);

    \draw (-0.5, 5*\cell + 0.15) -- ++(-0.5, 0) |- (-0.5, 16*\cell - 0.15)
        node[pos=0.25, left, inner sep=1pt] {$m$};
    \draw (-0.5, 0.15) -- ++(-0.5, 0) |- (-0.5, 5*\cell - 0.15)
        node[pos=0.25, left, inner sep=1pt] {$e$};

    \node[scorecol, anchor=south, inner sep=1pt] at (16*\cell, 16*\cell + 0.2) {16-bit score (bucket 76)};
    \node[black!60, anchor=west, inner sep=1pt] at (32*\cell + 0.3, 15.5*\cell) {p0};
    \node[planecol, anchor=west, inner sep=1pt] at (32*\cell + 0.3, 12.5*\cell) {p3};
    \node[black!60, anchor=west, inner sep=1pt] at (32*\cell + 0.3, 0.5*\cell) {p15};
    \node[anchor=north, inner sep=1pt] at (0.5*\cell, -0.1) {64};
    \node[anchor=north, inner sep=1pt] at (31.5*\cell, -0.1) {95};
    \node[anchor=north, font=\scriptsize, inner sep=1pt] at (16*\cell, -0.4) {(a) group $g=2$};
    \end{scope}

    % (b) Lane-chunk table placed side by side with (a), above the 512 B memory strip.
    \colorlet{chunk0}{orange!40}
    \colorlet{chunk1}{teal!30}
    \colorlet{chunk2}{violet!25}
    \colorlet{chunk3}{olive!35}
    \def\xo{54.5}
    \def\cw{4.2}
    \def\ch{3.45}
    \def\yt{14.2}
    \foreach \lane/\x in {0/0, 1/\cw, 2/2*\cw, 3/3*\cw, 31/4*\cw + 2.8} {
        \node[anchor=south, inner sep=1pt] at (\xo + \x + 0.5*\cw, \yt) {\lane};
        \foreach \row in {0, 1, 2, 3} {
            \fill[chunk\row] (\xo + \x, \yt - \row*\ch - \ch) rectangle ++(\cw, \ch);
            \draw[line width=0.3pt] (\xo + \x, \yt - \row*\ch - \ch) rectangle ++(\cw, \ch);
        }
    }
    \draw[scorecol, thick] (\xo + 2*\cw, \yt - 4*\ch) rectangle ++(\cw, 4*\ch);
    \node[anchor=south east, inner sep=1pt] at (\xo - 0.3, \yt) {lane};
    \foreach \row/\planes in {0/0--3, 1/4--7, 2/8--11, 3/12--15} {
        \node[anchor=east, inner sep=1pt] at (\xo - 0.3, \yt - \row*\ch - 0.5*\ch) {p\planes};
        \node at (\xo + 4*\cw + 1.4, \yt - \row*\ch - 0.5*\ch) {$\cdots$};
    }
    \node[anchor=north, font=\scriptsize, inner sep=1pt] at (\xo + 2*\cw + 1.4, -0.4) {(b) 4-plane chunks};

    % Linear memory strip spanning full width below (a) and (b).
    \def\ys{-9.2}
    \def\sw{19.4}
    \begin{scope}[xshift=1.2mm]
    \foreach \k in {0, 1, 2, 3} {
        \fill[chunk\k] (\k*\sw, \ys) rectangle ++(\sw, 3.6);
        \fill[scorecol] (\k*\sw + 2*\sw/32, \ys) rectangle ++(\sw/32, 3.6);
        \foreach \s in {1, ..., 31}
            \draw[black!40, line width=0.1pt] (\k*\sw + \s*\sw/32, \ys) -- ++(0, 3.6);
        \draw[line width=0.4pt] (\k*\sw, \ys) rectangle ++(\sw, 3.6);
    }
    \foreach \k/\txt in {0/{load 1: 512\,B}, 1/{load 2}, 2/{load 3}, 3/{load 4}}
        \node[anchor=north, inner sep=1pt] at (\k*\sw + 0.5*\sw, \ys - 0.2) {\txt};
    \node[anchor=south west, inner sep=1pt] at (0, \ys + 3.6) {memory $\to$ (groups 0--31, Eq.~\ref{eq:plane-index})};
    \end{scope}
\end{tikzpicture}
    \caption{Bit-sliced layout ($B = 2{,}048$, 64 groups of 32): (a) 16-bit scores transposed to \texttt{uint32} planes, (b) 4-plane chunks interleaved across 32 warp lanes for coalesced 512\,B loads.}
    \label{fig:bitslice}
    \Description{Diagram of the bit-sliced sketch layout showing a 16 by 32 bit grid for one bucket group and four-plane uint4 interleaving across 32 warp lanes.}
\end{figure}

\subsection{LSB-first bit-sliced comparator}
\label{sec:bitslicing}

Row-major 16-bit sketches need $B$ scalar comparisons per pair and leave 32-bit GPU bitwise pipelines underused.
At database upload, we transpose each row's $B$ scores into 32-bucket groups of 16 bit planes~\cite{bitweaving} (Figure~\ref{fig:bitslice}a), where plane $p \in [0, 16)$ of group $g \in [0, B/32)$ is a \texttt{uint32\_t} holding bit $p$ of buckets $32g \dots 32g+31$.
Each 32-group block interleaves planes across warp lanes in four-plane (\texttt{uint4}) chunks for coalesced 512\,B warp loads (Figure~\ref{fig:bitslice}b):
\begin{equation}
    \text{idx}(g, p) = 512\,w + 128\,c + 4\,\ell + (p \bmod 4),
    \label{eq:plane-index}
\end{equation}
in 32-bit words, where $w = \lfloor g/32 \rfloor$, $c = \lfloor p/4 \rfloor$, and $\ell = g \bmod 32$.

\textbf{Why sweep order determines instruction count.}
Database bit-sliced scans such as BitWeaving/V~\cite{bitweaving} sweep \emph{MSB-first} ($p = 15 \to 0$) so a single-column predicate can exit early once every lane is resolved.
Pairwise DDL comparison must resolve all 32 buckets across 16 planes to count $(L, E, H, Z)$, and any equal bucket needs every plane.
A warp-uniform exit can fire only once all 1,024 buckets of a warp's 32 groups differ.
Even a 1--2\% per-bucket match rate in the upper planes leaves most warp sweeps unable to exit early, so warp-vote checks cost more than the skipped planes save (Section~\ref{sec:eval:comparator}). cuDDL therefore never exits early.
In an MSB-first sweep, updating the less-than mask \texttt{lt} requires the equality-so-far mask \texttt{eq} as a guard:
\begin{equation}
    \texttt{lt}' = \texttt{lt} \lor (\texttt{eq} \land \neg q_p \land r_p), \qquad
    \texttt{eq}' = \texttt{eq} \land \neg(q_p \oplus r_p).
    \label{eq:msb-sweep}
\end{equation}
Because $\texttt{lt}'$ depends on \emph{four} 32-bit inputs $(\texttt{lt}, \texttt{eq}, q_p, r_p)$, it cannot run in a single 3-input \texttt{LOP3.LUT} instruction.
MSB-first comparison therefore needs three logic operations per plane: $\texttt{tmp} = \texttt{eq} \land \neg q_p \land r_p$, $\texttt{lt} \gets \texttt{lt} \lor \texttt{tmp}$, and updating \texttt{eq}.
Under \texttt{nvcc -O3}, the compiler merges the \texttt{lt} updates of two adjacent planes into one 3-input OR, so the loop executes 2.5 \texttt{LOP3.LUT} per plane, or 40 per 16-plane group.

Reversing the sweep to \emph{LSB-first} ($p = 0 \to 15$, with \texttt{lt} and \texttt{ne} starting at zero) applies the textbook full-subtractor borrow chain $\operatorname{MAJ}(\neg q_p, r_p, \texttt{lt})$ from bit-serial SIMD processors~\cite{batcher1980} and bit-sliced arithmetic~\cite{biham1997bitslice}. Every higher plane then overwrites lower planes whenever $q_p \neq r_p$:
\begin{equation}
    \texttt{lt}' = (\neg q_p \land r_p) \lor (\neg(q_p \oplus r_p) \land \texttt{lt}), \qquad
    \texttt{ne}' = \texttt{ne} \lor (q_p \oplus r_p).
    \label{eq:lsb-sweep}
\end{equation}
Each state bit now depends on exactly \emph{three} operands: $(q_p, r_p, \texttt{lt})$ and $(q_p, r_p, \texttt{ne})$.
For this two-word state, every plane updates both words, and each \texttt{LOP3.LUT} writes one 32-bit output. Two \texttt{LOP3.LUT} instructions per plane are therefore the minimum on NVIDIA GPUs and with AVX-512 \texttt{vpternlogd}. We have no lower bound for other state encodings or for schemes that amortise work across planes.
ARM SVE2 needs three instructions per plane (\texttt{EOR}, \texttt{ORR}, and \texttt{BSL}).

After the 16-plane loop, three \texttt{POPC} instructions recover the counts of a 32-bucket group: $L = \texttt{popc}(\texttt{lt})$, $H = \texttt{popc}(\texttt{ne}) - L$, and $E = o - \texttt{popc}(\texttt{ne})$, where $o$ counts occupied buckets and $Z = 32 - o$ (Algorithm~\ref{alg:lsb-loop}).
Rows with empty buckets need an 8-op OR-tree across planes to find $o$. Before each 24-query tile, cuDDL runs that OR-tree once per reference pair. When all $B$ buckets are occupied, which holds for nearly all megabase bacterial sketches, it skips the per-pair occupancy popcount inside the inner loop.

\begin{algorithm}[t]
  \caption{LSB-First Bit-Sliced Group Comparison}
  \label{alg:lsb-loop}
  \Fn{\texttt{CompareGroup(q, r, refAny, refFull)}}{
    \texttt{lt} $\gets 0$\;
    \texttt{ne} $\gets 0$\;

    \tcp{Unrolled LSB-to-MSB sweep (2 LOP3.LUT per plane)}
    \For{$p = 0$ \KwTo $15$}{
      \texttt{lt} $\gets (\neg \texttt{q}[p] \land \texttt{r}[p]) \lor (\neg(\texttt{q}[p] \oplus \texttt{r}[p]) \land \texttt{lt})$\;
      \texttt{ne} $\gets \texttt{ne} \lor (\texttt{q}[p] \oplus \texttt{r}[p])$\;
    }

    \tcp{Recover 32-bucket class counts via popcount}
    \texttt{L} $\gets$ \texttt{Popc(lt)}\;
    \texttt{D} $\gets$ \texttt{Popc(ne)}\;
    \texttt{H} $\gets$ \texttt{D} $-$ \texttt{L}\;
    \eIf{refFull}{
      \texttt{occ} $\gets 32$\;
    }{
      \texttt{occ} $\gets$ \texttt{Popc(ne} $\lor$ \texttt{refAny)}\;
    }
    \KwRet (\texttt{L}, \texttt{occ} $-$ \texttt{D}, \texttt{H}, $32 -$ \texttt{occ})\;
  }
\end{algorithm}
Each CTA stages 24 query rows in 96\,KiB of shared memory ($B = 2{,}048$) and streams reference pairs through registers at 124 registers per thread and zero spills.
For $B \in \{4{,}096, 8{,}192\}$, the kernel tiles 2,048-bucket chunks in shared memory, again with zero spills.

\textbf{Near-duplicate rows.}
RefSeq holds many strains whose sketches differ in a few dozen of 2,048 buckets.
After upload, cuDDL hashes 8 signatures of 8 buckets per row to find candidates. A row becomes a \emph{child} of a higher-ID \emph{base} row when the two differ in at most 160 buckets.
Exhaustive search compares queries with base rows only. A second kernel derives each child's counts from its base's result. For a changed bucket with base score $b$, child score $a$, and query score $v$, only that bucket's class changes. $L$ moves by $[v<a]-[v<b]$, $H$ by $[v>a]-[v>b]$, and $E$ follows from the bucket total.
The corrected counts are exact. A base is never a child, so corrections never chain.
Indexed, thresholded, and single-query searches compare every row.

\subsection{Conservative inverted index and low-plane filter}
\label{sec:indexing}

Thresholded queries require $E \ge m_{\min}$ equal non-zero buckets and prune unrelated pairs with a conservative inverted index or a 12-plane pre-filter.
The index maps each $(j, \text{score} \land \texttt{0x7fff})$ key to a sorted posting list of reference IDs.
Masking bit~15 halves dense offset tables and keeps the index conservative.
When no index is built, or when posting lists without bitmaps would cover more than 3\% of pairs, thresholded search falls back to a 12-plane pre-filter that ORs $q[p] \oplus r[p]$ over $p = 0\dots 11$ and prunes pairs with $B - \sum \texttt{popc}(\texttt{ne}) < m_{\min}$.
Every surviving pair runs the full LSB-first comparison, so indexed, filtered, and unfiltered search produce identical results.
\texttt{TOP-K} assigns disjoint query rows to warp-local min-heaps in shared memory keyed by 64-bit $(\text{WKID}, \neg\text{id})$, avoiding cross-CTA locks before cross-GPU merges.

\textbf{Verification.}
Unit tests check exact or bitwise parity against scalar CPU oracles for sketching, every comparator variant, near-duplicate corrections, indexed and filtered search, \texttt{TOP-K}, and sparse-file round trips.

\section{End-to-End Pipeline and Bottleneck Model}
\label{sec:pipeline}

\subsection{Decoupled database builds and async I/O}
\label{sec:decoupled}

cuDDL separates $O(N)$ database construction from $O(N^{2})$ comparison.
Bacterial RefSeq shrinks $\approx 300\times$ on disk, from 123.8\,GB of gzip FASTA to a 421\,MB \texttt{.cuddl} file at 100k genomes (including sequence names) and from 525.6\,GB to 1.69\,GB at 400k.
Later matrices, threshold sweeps, and top-$K$ queries then skip FASTA inflation.
Multi-node runs require an \texttt{MPI\_Allgather} between ingest and search regardless.

An async probe pool reads gzip trailers to size buffers and prefetches ahead on Lustre~\cite{lustre}.
In 100k RefSeq, 123.8\,GB of gzip inflates to $\approx 430$\,GB of ASCII (3.48$\times$).
cuDDL supports three inflation modes: host inflation with SIMD 2-bit packing (\texttt{cpu}), host inflation with GPU compaction (\texttt{hybrid}), and GPU inflation via \texttt{nvCOMP}~\cite{nvcomp} on SMs (\texttt{gpu}), which on Blackwell GPUs also routes $\le 4$\,MiB streams through the hardware decompression engine (\texttt{cuMemBatchDecompressAsync}).
An \texttt{automatic} policy selects \texttt{cpu} on Lustre, \texttt{gpu} on local NVMe for discrete GPUs, and zero-copy host inflation over NVLink-C2C on Grace Hopper.
Because DNA produces frequent short LZ77~\cite{lz77} matches ($\le 16$\,B), we apply three local, RFC~1951-compliant~\cite{rfc1951} patches (not yet upstreamed) to \texttt{libdeflate}~\cite{libdeflate}. They skip word copies 3--5 on matches $\le 16$\,B, add an 11-bit \texttt{pair\_decode\_table} that fuses length and distance symbol decoding into one lookup, and fold a preceding literal branchlessly into the same 11-bit entry.

\subsection{Output formats, sparse encoding, and topology}
\label{sec:contracts-topology}

Because raw pairwise counts $(L, E, H, Z)$ plus IDs take 24\,B/pair (120\,GB at 100k, 1.92\,TB at 400k), cuDDL provides three output formats:
\begin{enumerate}
    \item \textbf{Exhaustive dense or zero-suppressed sparse matrix ($m_{\min}=0$).} Dense mode writes implicit-ID 4\,B \texttt{float32} WKID tiles (20\,GB at 100k, 320\,GB at 400k). Because most pairs across a species-diverse archive have $\text{WKID} = 0$, \texttt{sparse\_\allowbreak similarity} compacts each GPU tile into a 1-bit non-zero bitmap plus packed \texttt{float32} scores, keeping every WKID bit-exact. Break-even lies at $31/32 = 96.9\%$ density, so the encoding suits species-diverse archives and expands dense single-species collections (Section~\ref{sec:eval:micro}).
    \item \textbf{Thresholded similarity graph ($m_{\min} > 0$).} The GPU compacts passing pairs into 12\,B edges of query ID, reference ID, and \texttt{float32} WKID.
    \item \textbf{Top-$K$ neighbours.} Fixed $O(NK)$ output takes 3.6\,MB at 100k genomes ($K=3$), so storage cost is negligible.
\end{enumerate}
Dense \texttt{float32}, \texttt{sparse\_similarity}, and 12\,B thresholded edges store symmetric WKID. To preserve asymmetric containment and completeness losslessly in the same 4\,B/pair dense budget (20\,GB at 100k, 320\,GB at 400k), \texttt{ranked\_counts} maps each $(L, E, H, Z)$ tuple with $L + E + H + Z = B$ to the unique combinatorial rank~\cite{knuth2011taocp4a} $R = p_1 + \binom{p_2}{2} + \binom{p_3}{3} < \binom{B+3}{3}$ of separators $p_1 = L$, $p_2 = L + E + 1$, and $p_3 = L + E + H + 2$. For $B = 2{,}048$, $\binom{2{,}051}{3} = 1.44 \times 10^{9} < 2^{31}$, and the encoding stays lossless for all $B \le 2{,}951$, including partially filled sketches ($Z > 0$). Larger $B$ use 8\,B \texttt{packed\_counts}. The GPU computes ranks on device and writes them through the same direct-DMA path as dense \texttt{float32} WKID, so exhaustive lossless counts share the dense 4\,B volume and regime boundaries.

At 4.1\,GB per million genomes, replicating the bit-sliced database across GPUs removes inter-GPU search traffic. A row-partitioned fallback covers databases that exceed VRAM.
Ranks claim upper-triangular tiles ($\le 2^{25}$ pairs, largest first) through passive-target MPI RMA (\texttt{MPI\_\allowbreak Fetch\_\allowbreak and\_\allowbreak op}) on rank~0.
On multi-GPU nodes where GPU pairs share PCIe switches to the host CPUs, a per-root-port lock above four ranks serialises paired host downloads while overlapping transfers with compute.
cuDDL writes 8\,MiB \texttt{O\_DIRECT} blocks locally (using 4-deep \texttt{io\_uring}~\cite{io_uring} where supported) or three-file page-cache stripes on Lustre. Durable runs call \texttt{fsync} on files and directories.

\subsection{Additive-overlap model and regime boundaries}
\label{sec:model}

Tiled search overlaps GPU comparison, PCIe download, and disk writes across double-buffered tiles, while setup and ingest run serially beforehand.
Perfect overlap gives the estimate $T_{\text{overlap}}$, and zero overlap gives the serial sum $T_{\text{serial}}$:
\begin{equation}
    \begin{aligned}
        T_{\text{overlap}} &= T_{\text{setup}} + T_{\text{ingest}} + \max(T_{\text{compare}}(N, \theta),\, T_{\text{download}},\, T_{\text{write}}), \\
        T_{\text{serial}}  &= T_{\text{setup}} + T_{\text{ingest}} + T_{\text{compare}}(N, \theta) + T_{\text{download}} + T_{\text{write}}.
    \end{aligned}
    \label{eq:pipeline-model}
\end{equation}
Here $T_{\text{setup}}$ covers listing (calibrated from single-node runs and scaled with $N/P$) plus all-gather and database upload (scaled with $N$, because every rank receives the full database).
The search mode $\theta$ sets $T_{\text{compare}}$. Exhaustive search runs all $N(N-1)/2$ comparisons at rate $R_{\text{cmp}}$. Indexed and filtered search compare only candidate pairs, whose number depends on how many register values the sketches share, so we measure their time per mode.
We label a run \emph{ingest-}, \emph{compare-}, \emph{PCIe-}, or \emph{storage-dominated} by the largest term in $T_{\text{overlap}}$.
The label names the largest term, not a stage that hides the others, because ingest runs serially before the overlapped search phase.
We therefore keep three questions apart. Which term is largest? Which term bounds the overlapped search? How do the CPU and GPU totals differ once serial ingest is added?

\textbf{Upfront validity predicates.}
Equation~\eqref{eq:pipeline-model} applies only when two checks pass before a run starts. First, writes target \emph{dedicated local storage}, excluding shared filesystems such as Lustre where cluster traffic depresses $BW_{\text{write}}$. Second, the host keeps \emph{reclaim-free memory}, so writes do not evict cached inputs. Under Linux \texttt{zone\_reclaim\_mode=1}, that requires interleaving tmpfs across NUMA nodes (\texttt{numactl --interleave=all}) or fitting cached input plus output in one node's RAM.

\textbf{Regime boundaries and CPU-vs.-GPU crossover.}
Setting $T_{\text{write}} = T_{\text{ingest}}$ gives the archive size above which writes become the largest term, from durable write bandwidth $BW_{\text{write}}$, per-genome ingest time $t_g$, and effective output bytes per pair $b_{\text{eff}}$:
\begin{equation}
    N^{*}(BW_{\text{write}}) = \frac{2\,t_g\,BW_{\text{write}}}{b_{\text{eff}}}.
    \label{eq:crossover}
\end{equation}
Node count $P$ cancels when ingest and local storage scale together.
Crossing $N^{*}$ changes only which term is largest, measuring ingest's shrinking share.
Writes and GPU search trade places at $BW_{\text{write}} = B_{\text{out}} / T_{\text{compare}}(N, \theta)$ (or $b_{\text{eff}} R_{\text{cmp}}$ for exhaustive search), above which comparison hides writes and the ingest boundary flattens at $N^{*}_{\text{cmp}} = 2 t_g R_{\text{cmp}}$.
The matched CPU pipeline (\texttt{cuDDL-CPU}) obeys Equation~\eqref{eq:pipeline-model} with $T_{\text{download}} = 0$ and host rates $(T_{\text{setup}}^{\text{CPU}}, T_{\text{ingest}}^{\text{CPU}}, R_{\text{cmp}}^{\text{CPU}})$.
In exhaustive resident search and write, the GPU beats the CPU only once the drive outruns the CPU comparator, $BW_{\text{write}} > b_{\text{eff}}\, R_{\text{cmp}}^{\text{CPU}}$ (equivalently $b_{\text{eff}} < BW_{\text{write}} / R_{\text{cmp}}^{\text{CPU}}$).
Below that line, both wait on the drive and tie in search; end to end, the GPU then gains only its ingest lead $T_{\text{ingest}}^{\text{CPU}} - T_{\text{ingest}}^{\text{GPU}}$.
Section~\ref{sec:eval:scaling} plots both boundaries and validates Equation~\eqref{eq:pipeline-model} across 45 GPU and eight \texttt{cuDDL-CPU} workloads.

\section{Experimental Evaluation}
\label{sec:eval}

\subsection{Experimental setup}
\label{sec:eval:setup}

\begin{table}[t]
    \centering
    \footnotesize
    \caption{Timing boundaries reported across our evaluation.}
    \label{tab:timing-boundaries}
    \renewcommand{\arraystretch}{1.05}
    \setlength{\tabcolsep}{3.5pt}
    \begin{tabularx}{\columnwidth}{@{}l>{\raggedright\arraybackslash}X>{\raggedright\arraybackslash}p{1.85cm}@{}}
        \toprule
        \textbf{Boundary} & \textbf{Includes and completion point} & \textbf{Used in} \\
        \midrule
        (i) Resident & In-memory kernel or loop to exit (CUDA events for \texttt{SKETCH}) & Secs.~\ref{sec:eval:comparator}--\ref{sec:eval:scaling} \\
        (ii) Buffered & Gzip read, inflate, sketch, write to OS acceptance & Sec.~\ref{sec:eval:micro} \\
        (iii) Synced & Same as (ii) plus \texttt{fsync} of files and dir. Cold runs drop the input page cache first, whereas warm runs keep it. Both write with \texttt{O\_DIRECT} & Primary E2E (Secs.~\ref{sec:eval:micro}--\ref{sec:eval:scaling}) \\
        (iv) \texttt{/dev/null} & Same as (ii), output discarded to \texttt{/dev/null} & Cluster scaling (Sec.~\ref{sec:eval:scaling}) \\
        \bottomrule
    \end{tabularx}
\end{table}

We evaluate cuDDL across three platforms:
\begin{itemize}
    \item \textbf{System A (workstation).} Xeon w9-3595X (60 cores, 120 threads, 256\,GB DDR5), RTX~5090 (32\,GB GDDR7, 1.8\,TB/s), 4\,TB Samsung 9100 PRO PCIe~5.0 $\times$4 NVMe (2.1\,TiB free).
    \item \textbf{System B (superchip).} GH200: 72-core Neoverse-V2 (480\,GB LPDDR5X) and H100 (96\,GB HBM3, 4.0\,TB/s) over NVLink-C2C (rated 450\,GB/s per direction, 295\,GB/s measured device to host), 960\,GB Samsung PM9A3 NVMe (1.40\,GB/s rated, 1.48\,GB/s \texttt{fio}~\cite{fio} sequential write).
    \item \textbf{System C (HPC cluster).} Three dual-socket SXM4 HGX nodes on Lustre (inputs spread over a pool of 32 object storage targets, OSTs), each with two EPYC 7713 CPUs (128 cores, 2\,TB RAM), eight 80\,GB SXM4 A100 GPUs (2.0\,TB/s HBM2e, PCIe~4.0 $\times$16 host links via four PEX PCIe switches), one 1.92\,TB Kioxia CD6-R local NVMe, and 200\,Gbps InfiniBand.
\end{itemize}

Binary IEC prefixes (KiB, MiB, GiB) denote memory and buffers, while SI prefixes (MB, GB, TB, GB/s) denote file sizes and transfer rates.
All runs use $k = 25$, $B = 2{,}048$, and $(e, m) = (5, 11)$ (4\,KiB/sketch) unless noted, compiled at \texttt{-O3} with CUDA~13.4, GCC~14.3, and \texttt{nvCOMP}~5.3 on Systems~A and~B, and CUDA~13.3, GCC~13.3, Open~MPI~5.0.3~\cite{openmpi}, and \texttt{nvCOMP}~5.0 on System~C.
We compare against 12 NUMA-pinned baselines at $k = 25$. \texttt{cuDDL-CPU} is our OpenMP~\cite{openmp} C++20 bit-sliced CPU port. It uses AVX-512 \texttt{vpternlogd} on A, SVE2 \texttt{BSL} on B, and AVX2 on C. It shares the GPU's near-duplicate deltas, 12-plane pre-filter, and inverted index (Sections~\ref{sec:comparison} and~\ref{sec:indexing}), and it overlaps 8\,MiB \texttt{O\_DIRECT} writes with comparison. We wrap SimdSketch ($b=8$)~\cite{simdsketch} with 128-row cache tiling and 8\,MiB writes ($B=2{,}048$ for speed, $B=4{,}096$ for 4\,KiB accuracy), except in Figure~\ref{fig:grid-e2e}, which runs the untiled upstream code. The others are BBTools DDL~\cite{dynamicdemilog}, Mash~2.3~\cite{mash}, \texttt{sketchlib.\allowbreak rust}~\cite{sketchlib_rust}, \texttt{pp-\allowbreak sketchlib}~\cite{poppunk}, Dashing~2~\cite{dashing2}, RabbitSketch~\cite{rabbitsketch}, \texttt{sourmash}~4.8~\cite{sourmash}, skani~\cite{skani}, HyperGen (CPU and GPU)~\cite{hypergen}, and \texttt{cuCollections} HLL++ (cardinality only)~\cite{cuCollections}.
Exact $k$-mer sets come from \texttt{cub-exact}, our GPU baseline that sorts and deduplicates each genome's canonical 25-mers with CUB~\cite{cccl} and intersects them by merging. Alignment ANI comes from MUMmer4 \texttt{nucmer}~\cite{mummer4}.

We order nested RefSeq subsets by BLAKE2b~\cite{blake2} hash to avoid species bias.
Single-node 100k runs (Systems~A and~B) use reconstructed RefSeq~211 (March 2022, 123.8\,GB gzip, 1.24\,MB/file). Cluster scaling (1k--400k) and System~C ablations use October 2026 RefSeq (498,017 bacterial assemblies, 131.4\,GB at 100k, 525.6\,GB at 400k, 1.31\,MB/file). Single-node and cluster 100k totals are therefore not directly comparable.
Timings report the median of three runs unless a caption gives another count, including both cold and warm synced \texttt{fsync} runs (Table~\ref{tab:timing-boundaries}). System~A's durable runs use two warm repeats and one cold run. Repeats spread by under 2\% of the median, except System~C end-to-end runs, which spread by up to 18\% because ingest varies with page-cache state. There, the first run of each job reads its input cold, and warm medians exclude it.

\textbf{Use of AI coding assistants.}
We used AI coding assistants (Anthropic Claude and Google Gemini) to help implement parts of the C++, CUDA, benchmark, and plotting code.
All algorithms, experimental designs, and verification against scalar oracles and hardware counters are our own.

\subsection{Accuracy and asymmetric contig containment}
\label{sec:eval:accuracy}

\textbf{Cardinality.}
Across 544 duplicate-free synthetic sets of $2^{8}$--$2^{24}$ items ($B = 2{,}048$, 4\,KiB cuDDL versus 8\,KiB \texttt{cuco} HLL++ at $p = 11$ in 32-bit words), uncapped Equation~\eqref{eq:min-mle} achieves 1.61\% mean absolute relative error, compared with 1.69\% for \texttt{cuco} HLL++.
On 1,000 real RefSeq genomes, uncapped cuDDL reaches 1.73\% mean error (1.58\% median, 3.98\% p95). That error is lower than \texttt{cuco} HLL++ at the same 4\,KiB ($p = 10$, 2.50\%, near its 2.6\% expected mean error), Dashing~2 (3.35\%), and RabbitSketch (3.59\%), but above BBTools DDL (1.43\%).
Capping the estimate at the number of inserted $k$-mers brings cuDDL to 1.23\%.
The advantage over HLL++ comes from \texttt{cuco} storing 6-bit registers in 32-bit words. A packed 6-bit HLL filling all 4\,KiB (5,461 registers) would expect about 1.1\% mean error (1.3\% for a power-of-two $p = 12$ sketch in 3\,KiB), below uncapped cuDDL.

\begin{figure}[!b]
    \centering
    \includegraphics[width=0.92\columnwidth]{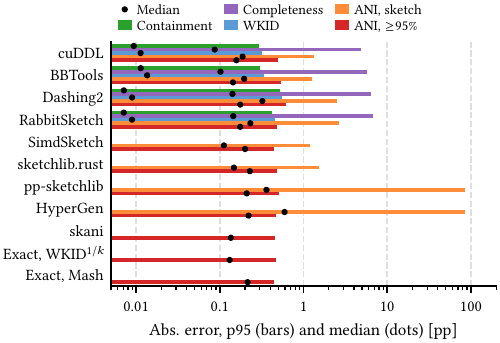}
    \caption{Pairwise error on 1,000 RefSeq genomes at 4\,KiB/sketch (median dots, p95 bars [pp]). \emph{ANI, sketch} scores against each tool's exact-$k$-mer formula, and \emph{ANI, $\geq$95\%} against \texttt{nucmer}.}
    \label{fig:pairwise-error}
    \Description{Horizontal log-scale bar chart showing median and p95 errors for containment, completeness, WKID, sketch ANI, and species-level ANI across sketching tools.}
\end{figure}

\textbf{Pairwise accuracy and Dashing~2 register width.}
We evaluate 1,000 RefSeq genomes at 4\,KiB per sketch against \texttt{cub-exact} and \texttt{nucmer} (Figure~\ref{fig:pairwise-error}), reserving \texttt{sourmash} for the contig test below.
Of 499,500 unordered pairs, 32,081 align over $\ge 15\%$ of length, including 13,301 species-level pairs ($\ge 95\%$ ANI).
On species-level pairs, every tool stays tightly clustered at 0.44--0.62\,pp p95 ANI error (0.49\,pp for cuDDL, 0.44\,pp for SimdSketch).
Below 95\% ANI (18,780 pairs), cuDDL holds 2.6\,pp p95 error, close to SimdSketch (2.4\,pp) and ahead of BBTools (2.8\,pp), skani (3.2\,pp), and the remaining 4\,KiB baselines (3.4--3.9\,pp).
At 4\,KiB, \texttt{pp-sketchlib} and HyperGen often share zero hits below 95\% ANI and collapse to 0\%.
On \emph{ANI, sketch}, cuDDL (1.3\,pp p95) tracks BBTools and SimdSketch (1.2--1.3\,pp) and roughly halves Dashing~2 and RabbitSketch (2.5--2.7\,pp).
SimdSketch has the lowest whole-genome ANI error in both strata, confirming that cuDDL reproduces DDL's accuracy rather than beating Jaccard tools on whole genomes.

Because unrelated pairs dominate Figure~\ref{fig:pairwise-error}, we stratify a 100-genome subset configured to 4\,KiB per sketch across all tools (4,950 pairs).
On related pairs ($\text{WKID} \ge 0.05$, $n=823$, and $\text{ANI} \ge 95\%$, $n=587$), cuDDL's p95 WKID error is 1.95 and 1.91\,pp versus BBTools' 1.64 and 1.70\,pp. Pairs that share a genome are not independent, so we bootstrap by resampling the 100 genomes. The 90\% CIs of the mean WKID-error gap include zero in both strata ($[-0.056, +0.251]$ and $[-0.173, +0.202]$\,pp).
Two one-sided tests~\cite{schuirmann1987tost} at the 5\% level accept equivalence only for margins wider than $\pm 0.251$ and $\pm 0.202$\,pp, or 39\% and 31\% of BBTools' mean errors (0.64 and 0.66\,pp). The data rule out large mean gaps, not small ones, and they do not bound the p95 gap.
On 100 species-clustered RefSeq genomes, 4\,KiB cuDDL beats Dashing~2's 16-bit mode (2,048 registers, 16\,KiB stored) on cardinality, WKID, and $\ge 95\%$ ANI error. Its 8-bit mode with 4,096 registers (32\,KiB stored) edges past cuDDL on pairwise WKID and $\ge 95\%$ ANI (both median and p95) and on p95 cardinality, while cuDDL keeps lower median cardinality error (0.82\% versus 1.05\%).

\begin{table}[t]
    \centering
    \scriptsize
    \caption{Asymmetric contig containment against 40 chromosomes (mean 4.06\,Mbp, 2\% uniform substitutions): p95 WKID / ANI error [pp] vs.\ exact 25-mer truth. Bold marks the lowest 4\,KiB value.}
    \label{tab:contig-containment}
    \renewcommand{\arraystretch}{1.0}
    \setlength{\tabcolsep}{0pt}
    \begin{tabular*}{\columnwidth}{@{\extracolsep{\fill}}lrrrrrrr@{}}
        \toprule
        & & \multicolumn{4}{c}{\textbf{Equal budget (4\,KiB)}} & \multicolumn{2}{c}{\textbf{Larger budget}} \\
        \cmidrule(lr){3-6}\cmidrule(l){7-8}
        \textbf{Len} & $\overline{E{+}H}$ & \textbf{cuDDL} & \textbf{BBTools} & \textbf{sourm.\,10k} & \textbf{SimdSk.} & \textbf{Dash.\,16b} & \textbf{sourm.\,1k} \\
        & & & & \textbf{(3.1\,K)} & & \textbf{(16\,K)} & \textbf{(31\,K)} \\
        \midrule
        5\,k$^{\dagger}$  & 2.7   & \textbf{60.3/98.0} & 61.6/98.1 & 64.8/98.3 & --/98.1 & 83.4/98.1 & 42.3/2.60 \\
        10\,k$^{\dagger}$ & 5.4   & 47.3/9.75 & \textbf{44.2/4.95} & 63.5/98.2 & --/98.1 & 43.1/4.70 & 28.5/1.82 \\
        20\,k             & 10.2  & 31.1/\textbf{2.33} & \textbf{28.9}/2.40 & 61.3/98.1 & --/20.2 & 40.1/3.56 & 21.3/1.72 \\
        50\,k             & 26.6  & 19.6/1.15 & \textbf{16.1/1.07} & 58.4/97.9 & --/15.7 & 24.2/1.40 & 8.59/0.61 \\
        200\,k            & 107.5 & \textbf{7.19/0.48} & 11.0/0.67 & 23.2/1.35 & --/10.2 & 13.2/0.97 & 6.12/0.39 \\
        1\,M              & 494.9 & \textbf{4.71/0.29} & 4.90/0.31 & 8.24/0.50 & --/4.61 & 5.66/0.39 & 2.77/0.18 \\
        \bottomrule
    \end{tabular*}
    \par\smallskip\raggedright\scriptsize
    $\overline{E{+}H}$: mean DDL sample buckets (Equation~\eqref{eq:pairwise-metrics}). $^{\dagger}$At 5--50\,kbp, \texttt{sourmash} $s{=}10\text{k}$ leaves 29, 18, 7, and 1 of 40 contigs empty. In DDL, 5 of 40 at 5\,kbp and 1 of 40 at 10\,kbp reach $E{+}H{=}0$. \texttt{sketchlib.rust} (4\,KiB) reaches 4.75--25.9\,pp at 10\,kbp--1\,Mbp and 98.1\,pp at 5\,kbp.
\end{table}

\textbf{Length-asymmetric contig containment.}
Table~\ref{tab:contig-containment} sweeps contig lengths from 5\,kbp to 1\,Mbp ($800\times$ to $4\times$ asymmetry) against 40 RefSeq chromosomes at 2\% substitution divergence.
At 4\,KiB, Jaccard-only SimdSketch and \texttt{sketchlib.rust} incur 16--23\,pp p95 ANI error across 20--50\,kbp and fail at 10\,kbp, while 3.1\,KiB \texttt{sourmash} ($s=10{,}000$) leaves contigs empty through 50\,kbp and trails cuDDL 1.7--3.2$\times$ at 200\,kbp--1\,Mbp.
Fixed-size 4\,KiB cuDDL tracks BBTools and beats 16\,KiB Dashing~2 from 20\,kbp onward ($\overline{E{+}H} \ge 10$).
Because cuDDL and BBTools differ in both $k$-mer hashing and cardinality estimation, we did not isolate which difference explains cuDDL's slightly higher cardinality and short-contig errors.

\subsection{Comparator ablation, \texorpdfstring{$B$}{B}-tiling, and 1.5M scaling}
\label{sec:eval:comparator}

\begin{table}[t]
    \centering
    \footnotesize
    \renewcommand{\arraystretch}{1.0}
    \caption{Single-GPU comparator ablation on 100k genomes ($5\times 10^{9}$ pairs, 8\,B \texttt{packed\_pairwise\_counts}, median of 3 runs, RTX~5090 at 2,587\,MHz). \texttt{LOP3}: static \texttt{LOP3.LUT}+\texttt{ULOP3.LUT} count on \texttt{sm\_80}, \texttt{sm\_90}, and \texttt{sm\_120}.}
    \label{tab:lop3-isolation}
    \setlength{\tabcolsep}{0pt}
    \begin{tabular*}{\columnwidth}{@{\extracolsep{\fill}}lrrrrrr@{}}
        \toprule
        \textbf{Variant} & \textbf{A100} & \textbf{H100} & \textbf{5090} & \textbf{vs.} & \textbf{\texttt{LOP3}} & \textbf{Regs} \\
        & \textbf{[ms]} & \textbf{[ms]} & \textbf{[ms]} & \textbf{Scalar} & \textbf{80/90/120} & \\
        \midrule
        Scalar (1w)       & 18,214 & 9,331 & 6,451 & 1.00$\times$ & 21/21/11 & 30--39 \\
        16b SWAR (1w)     & 12,911 & 5,212 & 6,343 & 1.02--1.79$\times$ & 25/25/27 & 40 \\
        Tiled 16b$^{\dagger}$ & 9,984 & 5,990 & 3,302 & 1.56--1.95$\times$ & 803/803/864 & 108--114 \\
        Tiled SWAR$^{\ddagger}$ & 11,224 & 5,945 & 2,782 & 1.57--2.32$\times$ & 995/995/864 & 113--127 \\
        BS 2-input        & 2,978  & 1,790 & 938   & 5.21--6.88$\times$ & 710/710/686 & 113--121 \\
        BS MSB (2.5 op)   & 1,637  & 972   & 543   & 9.60--11.9$\times$ & 410/410/405 & 115--120 \\
        \textbf{BS LSB (2 op)} & \textbf{1,359} & \textbf{809} & \textbf{493} & \textbf{11.5--13.4$\times$} & \textbf{346/346/349} & \textbf{124} \\
        \bottomrule
    \end{tabular*}
    \par\smallskip\raggedright\scriptsize
    1w: 1 warp/pair. BS: bit-sliced. 2-input: an opaque zero operand stops \texttt{nvcc} from fusing the LSB sweep's 2-input logic into 3-input \texttt{LOP3}, and each 2-input op still compiles to one \texttt{LOP3.LUT}. $^{\dagger}$Same 24-query 96\,KiB tiling with packed 16-bit SIMD (\texttt{\_\_vcmpltu2}/\texttt{\_\_vcmpeq2}). $^{\ddagger}$\texttt{Tiled 16b} with hand-written borrow-isolated SWAR in place of the intrinsics.
\end{table}

Table~\ref{tab:lop3-isolation} isolates each algorithmic step across our GPU architectures on 5.00\,Gpairs from 100k synthetic full sketches (which have no near duplicates).
Because the comparator's work does not depend on score values, we draw these sketches from a fixed-seed \texttt{mt19937\_64} with exponents 9--16 and uniform mantissas.
Every variant compiles with zero register spills and matches our scalar oracle.
Adding 24-query, 96\,KiB shared-memory tiling with packed 16-bit SIMD intrinsics (\texttt{Tiled 16b}) speeds up RTX~5090 by 1.92$\times$ and A100 by 1.29$\times$ over untiled 16-bit SWAR, but trails untiled SWAR on H100.
Compared with the fastest row-major kernel on each GPU (\texttt{Tiled SWAR} on RTX~5090, \texttt{Tiled 16b} on A100, untiled SWAR on H100), vertical bit-slicing is \textbf{5.65$\times$ faster on RTX~5090, 7.35$\times$ on A100, and 6.44$\times$ on H100}.
Most of this gain comes from bit-slicing itself, as in BitWeaving/V~\cite{bitweaving}.
An MSB-first sweep already runs 5.1--6.1$\times$ faster than the fastest row-major kernel on each GPU.
Under identical \texttt{nvcc -O3} compilation, tiling, and memory loads, reversing the sweep from MSB-first to LSB-first adds \textbf{1.20$\times$ on A100 and H100 and 1.10$\times$ on RTX~5090}.
Early exit does not rescue MSB-first. On synthetic sketches, two buckets share their top 12 bits with probability $2^{-10}$, so $(1 - 2^{-10})^{1024} \approx 37\%$ of warp sweeps could stop four planes early. On real 100k RefSeq sketches, 1.5--1.6\% of bucket pairs share their top 12 bits, leaving only 24--25\% of sweeps able to stop early. Checking the exit after every plane slows MSB-first comparison 2.06--2.08$\times$ on A100 and H100, and checking every four planes still costs 1.13--1.15$\times$.

Nsight Compute (NCU) counters ($N = 4{,}096$ tile) confirm that speedup tracks dynamic ALU work.
Versus \texttt{Tiled 16b}, bit-slicing cuts \texttt{inst\_executed\_pipe\_alu} 7.56$\times$ on H100 and 8.94$\times$ on RTX~5090, and cuts load/store unit (LSU) instructions 4.12$\times$ on H100 and 4.08$\times$ on RTX~5090.
Reversing MSB- to LSB-first holds occupancy (25.0\% H100, 33.3\% 5090) fixed and keeps LSU counts within 1\% (37.5M on H100, and 37.5M to 37.9M on RTX~5090) while cutting dynamic ALU instructions \textbf{18.6\% on H100} (722.6M to 588.4M) and \textbf{15.1\% on RTX~5090} (748.2M to 635.2M).
The H100 cut matches the SASS exactly. Per pair, MSB-first issues 80 \texttt{LOP3} and LSB-first 64, plus the same 6.2 other ALU instructions (86.2 versus 70.2).
On this tile, the LSB-first kernel sustains 91.9\% of the H100 ALU pipe's peak over active cycles and 81.3\% over elapsed cycles, at 1.4\% DRAM utilisation. SWAR sketching hashes 430\,GB of inflated bases in 1.72\,s (250\,GB/s) at 81.5\% of the SM's Speed-of-Light (SOL) peak throughput.

\begin{figure}[!b]
    \centering
    \includegraphics[width=0.94\columnwidth]{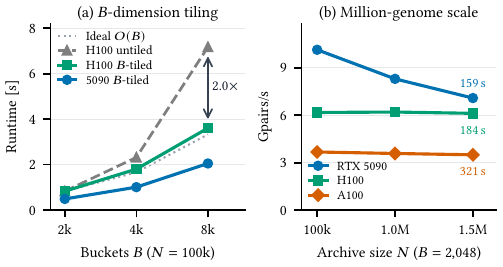}
    \caption{Resident compare scaling (output discarded): (a) $B$-tiling to $B = 8{,}192$ at 100k, and (b) single-GPU throughput on 8\,B \texttt{packed\_pairwise\_counts} to 1.5M genomes (1.125\,Tpairs).}
    \label{fig:scale-btiling}
    \Description{Two-panel plot. Panel (a) shows 100k comparison runtime across B = 2048, 4096, and 8192 for H100 untiled, H100 B-tiled, and RTX 5090 B-tiled compared against ideal linear scaling. Panel (b) shows single-GPU throughput in Gpairs/s from 100k to 1.5M genomes for RTX 5090, H100, and A100 with 1.5M wall times of 159 s, 184 s, and 321 s.}
\end{figure}

\textbf{Near-linear $B$-tiling and million-genome scaling.}
At $B \in \{4{,}096, 8{,}192\}$ (Figure~\ref{fig:scale-btiling}a), $B$-tiling speeds H100 1.3$\times$ and 2.0$\times$ over untiled (124 registers, zero spills), with each doubling of $B$ costing 2.0--2.2$\times$.
To test the compare-dominated regime of Equation~\eqref{eq:pipeline-model}, we compare synthetic sketches resident up to $N = 1.5\text{M}$ (1.125\,Tpairs) with output discarded (Figure~\ref{fig:scale-btiling}b).
At 1.5M genomes, H100 holds 99\% of its 100k rate (184\,s) and A100 holds 95\% (321\,s), whereas RTX~5090 drops 30\% (159\,s) under its 575\,W power cap.

\subsection{Single-node throughput and sparse output}
\label{sec:eval:micro}

\begin{figure}[t]
    \centering
    \includegraphics[width=0.94\columnwidth]{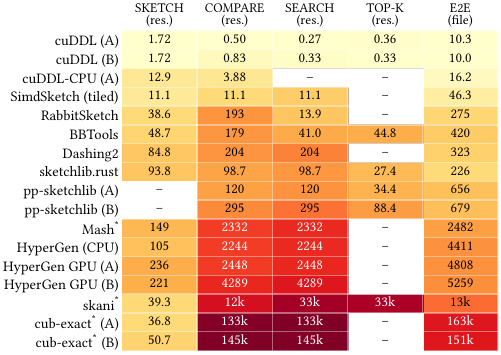}
    \caption{100k RefSeq single-node runtimes [s] on System~A unless marked, shaded by log slowdown. Stages use resident timing. \texttt{E2E} sums separate warm-buffered sketch and compare processes (\texttt{cuDDL-CPU} uses its synced dense run from Table~\ref{tab:cpu-gpu}). Unindexed tools repeat \texttt{COMPARE} in \texttt{SEARCH}, Mash reports wall time, and asterisks mark 10k projections.}
    \label{fig:micro-ops-100k}
    \Description{Heatmap table of 100k RefSeq runtimes across SKETCH, COMPARE, SEARCH, TOP-K, and E2E for cuDDL, cuDDL-CPU, SimdSketch, RabbitSketch, BBTools, Dashing 2, sketchlib.rust, pp-sketchlib, Mash, HyperGen, skani, and cub-exact.}
\end{figure}

\textbf{In-memory stages.}
In Figure~\ref{fig:micro-ops-100k}, \texttt{SKETCH} times in-memory sketching without reading or inflation (except Mash and \texttt{cuDDL-CPU}). cuDDL's kernels take about 1.72\,s on both RTX~5090 and H100 (we did not profile why the RTX~5090 does not lead), versus 11--105\,s for CPU baselines. With inflation, warm ingest takes 7.3\,s on System~A and 6.3\,s on System~B.
On real 100k RefSeq sketches with deltas off, exhaustive \texttt{COMPARE} takes 0.50\,s on RTX~5090 (10.1\,Gpairs/s) and 0.83\,s on H100 (6.0\,Gpairs/s), beating \texttt{cuDDL-CPU} 7.8--8.5$\times$.
Across our 100k and 400k corpora, 49\% and 53\% of rows become near-duplicate children (mean 59 changed buckets), so enabling deltas speeds real GPU comparison 1.07--1.20$\times$ across all three GPUs.
Among GPU tools, \texttt{pp-sketchlib} takes 120--295\,s because it fits core and accessory distances over five $k$ values.
Indexed \texttt{SEARCH} ($m_{\min}=5$) takes 0.27\,s on System~A, 51$\times$ faster than RabbitSketch.

\begin{table}[!b]
    \centering
    \footnotesize
    \renewcommand{\arraystretch}{0.96}
    \caption{Zero-suppressed \texttt{sparse\_similarity} vs.\ dense 4\,B \texttt{float32} on full synced \texttt{fsync} runs (100k on A and B, 400k on one System~C A100, with C medians over 3--6 warm and 5 cold runs).}
    \label{tab:optb-sparse}
    \setlength{\tabcolsep}{0pt}
    \begin{tabular*}{\columnwidth}{@{\extracolsep{\fill}}llrrrrr@{}}
        \toprule
        \textbf{Sys., $N$} & \textbf{Format} & \textbf{Size} & \textbf{Cold} & \textbf{Warm} & \textbf{Search+} & \textbf{Speedup} \\
        & & \textbf{[GB]} & \textbf{[s]} & \textbf{[s]} & \textbf{Write [s]} & \textbf{(C/W)} \\
        \midrule
        A, 100k & Dense & 20.00 & 13.88 & 9.47 & 1.85 & 1.00$\times$ \\
        A, 100k & \textbf{Sparse} & \textbf{6.10} & \textbf{12.50} & \textbf{8.40} & \textbf{0.78} & \textbf{1.11/1.13$\times$} \\
        \midrule
        B, 100k & Dense & 20.00 & 36.29 & 19.95 & 13.49 & 1.00$\times$ \\
        B, 100k & \textbf{Sparse} & \textbf{6.10} & \textbf{26.93} & \textbf{10.58} & \textbf{4.13} & \textbf{1.35/1.89$\times$} \\
        \midrule
        C, 400k & Dense & 320.0 & 359.2 & 330.7 & 261.5 & 1.00$\times$ \\
        C, 400k & \textbf{Sparse} & \textbf{103.7} & \textbf{183.9} & \textbf{156.5} & \textbf{85.0} & \textbf{1.95/2.11$\times$} \\
        C, 400k & $m_{\min}{=}20$ (lossy) & 64.28 & 152.4 & 122.5 & 53.3 & 2.36/2.70$\times$ \\
        \bottomrule
    \end{tabular*}
\end{table}

\textbf{Durable runs and sparse output.}
Table~\ref{tab:optb-sparse} compares dense 4\,B output against \texttt{sparse\_similarity} on synced \texttt{fsync} runs. On 100k RefSeq~211, only 27.4\% of pairs are non-zero, shrinking output 3.3$\times$ (from 20 to 6.1\,GB).
On System~B's 1.5\,GB/s NVMe, sparse encoding cuts search-and-write time 3.3$\times$, making ingest the largest term again (6.3 of 10.6\,s).
On System~A's PCIe~5.0 NVMe, 100k outputs fit inside the drive's dynamic SLC cache, which holds 12.9--13.3\,GB/s for the first 550\,GiB before dropping to 1.6\,GB/s by 650\,GiB.
Because sparse break-even lies at 96.9\% density, single-species collections backfire: among the 10,490 \emph{E.~coli} assemblies in RefSeq~211, every pair has $E \ge 20$, so sparse output grows 3\% over dense and $m_{\min}=20$ edges triple it, whereas 10,490 random RefSeq genomes still shrink 3.3$\times$.

\begin{table}[t]
    \centering
    \footnotesize
    \renewcommand{\arraystretch}{0.96}
    \caption{\texttt{cuDDL-CPU} vs.\ GPU cuDDL with matched encodings and \texttt{fsync} writer [s]. Top: resident search and write (median of 3 runs, 2 on A 100k GPU). Bottom: warm end-to-end from gzip FASTA (CPU median of 2, GPU from Table~\ref{tab:optb-sparse}). Both sides use deltas on dense and sparse output, and their fastest pruning mode at $m_{\min}{=}20$ (best CPU tile per $N$).}
    \label{tab:cpu-gpu}
    \setlength{\tabcolsep}{0pt}
    \begin{tabular*}{\columnwidth}{@{\extracolsep{\fill}}llrrrrrr@{}}
        \toprule
        & & \multicolumn{2}{c}{\textbf{Dense}} & \multicolumn{2}{c}{\textbf{Sparse}} & \multicolumn{2}{c}{$m_{\min}{=}20$} \\
        \textbf{Sys., $N$} & \textbf{CPU, threads} & \textbf{CPU} & \textbf{GPU} & \textbf{CPU} & \textbf{GPU} & \textbf{CPU} & \textbf{GPU} \\
        \midrule
        A, 100k & AVX-512, 120 & 3.33 & 1.85 & 3.25 & 0.78 & 2.96 & 0.56 \\
        A, 400k & AVX-512, 120 & -- & -- & 44.41 & 8.01 & 42.83 & 7.43 \\
        B, 100k & SVE2, 72 & 13.73 & 13.49 & 5.02 & 4.13 & 3.89 & 2.03 \\
        C, 400k & AVX2, 128 & 261.9 & 261.5 & 85.9 & 85.0 & 65.4 & 53.3 \\
        \midrule
        \multicolumn{8}{@{}l}{\textit{End to end, all-CPU pipeline versus GPU pipeline}} \\
        B, 100k & SVE2, 72 & 26.43 & 19.95 & 17.63 & 10.58 & 16.67 & 8.56 \\
        C, 400k & AVX2, 128 & 326.6 & 330.7 & 150.4 & 156.5 & 130.5 & 122.5 \\
        \bottomrule
    \end{tabular*}
\end{table}

\textbf{When does the GPU shorten the run?}
Table~\ref{tab:cpu-gpu} compares GPU cuDDL with \texttt{cuDDL-CPU} using identical encodings, writer, and near-duplicate deltas (which halve 400k CPU comparison on System~C, from 114 to 58\,s, versus 1.07--1.20$\times$ on GPUs).
On dense output (Systems~B and C), CPU and GPU tie within 2\% because both wait on the 1.2--1.5\,GB/s drive.
Compact output shifts the bottleneck to CPU compute while the GPU stays drive-bound. On sparse output, 128 EPYC cores still fill the drive while 72 Grace cores fall 1.2$\times$ behind. On $m_{\min}=20$, both CPUs trail (1.2$\times$ on C, 1.9$\times$ on B), and at species-level $m_{\min}=330$ ($\text{ANI} \ge 95\%$, 1.55\,GB), B's GPU stays drive-bound at 1.1\,s, leading 72 cores 2.9$\times$ in search and 2.1$\times$ end to end.
End to end from gzip FASTA (Table~\ref{tab:cpu-gpu}, bottom), 128-core host sketching on System~C adds only 1\,s over the GPU pipeline's host inflation (64 vs.\ 63\,s), so all three formats stay within 7\% and are indistinguishable at $n=2$ against GPU warm-ingest variance (148--176\,s).
On System~B, moving packing and sketching off the H100 doubles 72-core ingest (12.6 vs.\ 6.3\,s), giving the GPU a 1.3$\times$ end-to-end lead on dense output and 1.7--1.9$\times$ on compact output.
System~A's 400k dense times depend on SLC write history, so we omit an all-CPU end-to-end row there. Where its SLC cache absorbs compact resident output, RTX~5090 leads 120 AVX-512 threads 4.2--5.8$\times$.
\texttt{cuDDL-CPU} reaches 33--62\% of CPU logic peak (Table~\ref{tab:stage-references}), so further tuning would narrow these gaps, and Table~\ref{tab:cpu-gpu} does not normalise hardware cost or CPU energy. With output discarded and deltas enabled, H100 leads 72 cores 6.7$\times$ and A100 leads 128 cores 3.1$\times$. Quantised 16-bit WKID (\texttt{similarity16}, well within 2\,pp p95 error) halves 400k dense output to 160\,GB and runs 1.7$\times$ faster warm on one A100 (195\,s).

\textbf{Energy per pair.}
Excluding storage and cooling, exhaustive 100k cuDDL comparison draws \textbf{0.84\,$\mu$J/pair} (4.22\,kJ, or 13.2\,kJ with sketching) on one System~C A100 node (RAPL CPUs and NVML GPU, no DRAM) and \textbf{0.19\,$\mu$J/pair} (0.96\,kJ, or 4.59\,kJ with sketching) on System~B's GH200 module (with LPDDR5X).
On System~C's 128 EPYC cores alone, comparison draws 1.93\,$\mu$J/pair (9.63\,kJ) for cache-tiled SimdSketch (Oct.~2026), 7.05\,$\mu$J/pair (35.2\,kJ) untiled, and 13.9\,$\mu$J/pair (69.6\,kJ) for BBTools.

\textbf{Inflation backends and DNA-tuned \texttt{libdeflate}.}
Our three \texttt{libdeflate} patches match \texttt{zlib}~\cite{zlib} and \texttt{zlib-ng}~\cite{zlibng} byte for byte on 1,000 RefSeq and 121 non-DNA files, with zero findings across 136M ASan+UBSan libFuzzer and 67M differential-fuzzing inputs against unpatched \texttt{libdeflate}.
Inflation rates count inflated bytes, while read, ingest, and build rates count gzip bytes. On RefSeq DNA, the patches raise single-thread inflation from 1.29 to 1.83\,GB/s on System~B (1.42$\times$, vs.\ 0.54\,GB/s for \texttt{zlib}) and from 1.32 to 1.75\,GB/s on System~A (1.33$\times$, vs.\ 0.79\,GB/s for \texttt{zlib-ng}), lifting 72-core inflation from 63.2 to 75.4\,GB/s. Non-DNA streams lose 11--21\% single-thread speed while staying above each system library. On System~B, zero-copy host inflation builds 100k warm in 7.04\,s vs.\ 7.51\,s (\texttt{gpu}) and 9.70\,s (\texttt{cpu}). GPU \texttt{nvCOMP} wins on A, while 128 EPYC cores beat one A100 on C (warm and cold from Lustre).
On an NVIDIA~B300, 55\% of 100k RefSeq files (71\% of inflated bytes) exceed the decompression engine's 4\,MiB cap and fall back to SMs, so it adds little speed to plain gzip builds without BGZF.

\begin{figure}[!b]
    \centering
    \includegraphics[width=0.74\columnwidth]{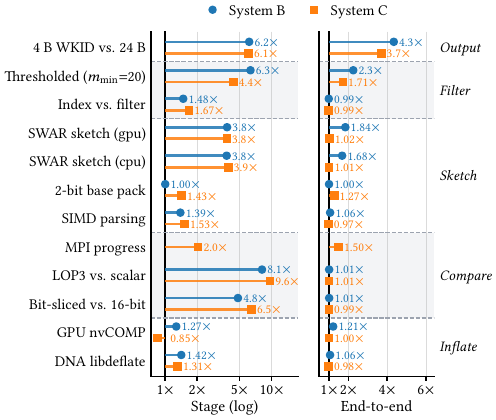}
    \caption{Single-feature ablation speedups on 100k warm \texttt{fsync} runs (median paired ratios). E2E uses $m_{\min}{=}20$, except dense 4\,B for compare.}
    \label{fig:ablation}
    \Description{Two-panel lollipop plot showing stage speedups (log scale) and end-to-end speedups for Systems B and C.}
\end{figure}

\begin{figure*}[t]
    \centering
    \begin{subfigure}[t]{0.32\linewidth}
        \centering
        \includegraphics[width=\linewidth]{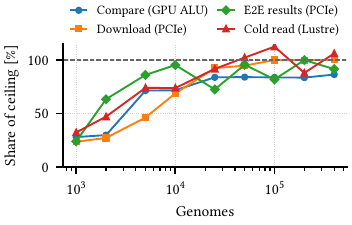}
        \caption{Share of reference rate, 1 A100.}
        \label{fig:grid-saturation}
    \end{subfigure}\hfill
    \begin{subfigure}[t]{0.32\linewidth}
        \centering
        \includegraphics[width=\linewidth]{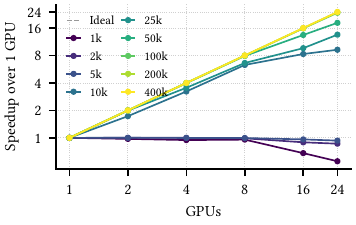}
        \caption{Device-resident strong scaling.}
        \label{fig:grid-strong}
    \end{subfigure}\hfill
    \begin{subfigure}[t]{0.32\linewidth}
        \centering
        \includegraphics[width=\linewidth]{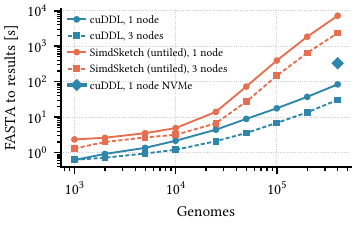}
        \caption{FASTA to results on 1 and 3 nodes.}
        \label{fig:grid-e2e}
    \end{subfigure}
    \caption{System~C scaling across 1--24 A100 GPUs. In (c), output is written to \texttt{/dev/null} except for the 400k synced NVMe diamond.}
    \Description{Three plots showing single-A100 saturation across corpus size, 24-GPU device-resident strong scaling, and 1- to 3-node end-to-end scaling up to 400k genomes.}
    \label{fig:multi-gpu-scaling}
\end{figure*}

\begin{table}[!b]
    \centering
    \footnotesize
    \renewcommand{\arraystretch}{0.92}
    \caption{Measured stage throughput relative to standalone microbenchmarks (top) and to hardware or instruction-rate peaks (bottom). Ratios use unrounded measurements.}
    \label{tab:stage-references}
    \setlength{\tabcolsep}{2.6pt}
    \begin{tabularx}{\columnwidth}{@{}l>{\raggedright\arraybackslash}Xrrr@{}}
        \toprule
        \textbf{Stage (Sys.)} & \textbf{Reference} & \textbf{Meas.} & \textbf{Ref.} & \textbf{Ratio} \\
        \midrule
        \multicolumn{5}{@{}l}{\textit{Relative to standalone microbenchmark}} \\
        Cold reads (C) & Lustre 32-OST & 5.49\,GB/s & 5.47\,GB/s & 100.4\% \\
        Cold build (A) & 100k cold read & 10.68\,GB/s & 10.93\,GB/s & 97.7\% \\
        NVMe write (B) & \texttt{fio} \texttt{O\_DIRECT} & 1.48\,GB/s & 1.48\,GB/s & 100.3\% \\
        NVMe write (C) & \texttt{dd} \texttt{O\_DIRECT} & 1.22\,GB/s & 1.23\,GB/s & 99.4\% \\
        Warm build (C) & Read+inflate$^{\dagger}$ & 8.32\,GB/s & 7.96\,GB/s & 104.5\% \\
        D2H 8-A100 (C) & 4$\times$ \texttt{nvband.} & 103.0\,GB/s & 103.9\,GB/s & 99.1\% \\
        \midrule
        \multicolumn{5}{@{}l}{\textit{Relative to hardware peak}} \\
        All-pairs ALU (B) & NCU, active cycles & 91.9\% & 100\% & 91.9\% \\
        Sketch SM (B) & NCU SOL & 81.5\% & 100\% & 81.5\% \\
        Warp-inst (B) & H100 ALU peak & 433\,G/s & 523\,G/s & 82.9\% \\
        CPU logic (A) & \texttt{vpternlogd} loop & 165\,G/s & 288\,G/s & 57.3\% \\
        CPU logic (B) & SVE \texttt{EOR} loop & 536\,G/s & 871\,G/s & 61.6\% \\
        CPU logic (C) & AVX2 \texttt{vpxor} loop & 412\,G/s & 1,254\,G/s & 32.9\% \\
        \bottomrule
    \end{tabularx}
    \par\smallskip\raggedright\scriptsize
    $^{\dagger}$Serial 100k page-cache reads (7.18\,s) plus 128-core \texttt{libdeflate} (9.32\,s) total 16.50\,s. cuDDL overlaps them into 15.78\,s.
\end{table}

\textbf{Stage ablations.}
Figure~\ref{fig:ablation} ranks single-feature ablations on warm 100k \texttt{fsync} runs (System~B $n=3$, 16-GPU System~C $n=5$).
Consistent with Equation~\eqref{eq:pipeline-model}, shrinking output records from 24\,B to 4\,B (3.7--4.3$\times$ faster wall time) and writing $m_{\min}=20$ graphs (1.71--2.3$\times$) give the largest end-to-end speedups.
Bit-slicing and \texttt{LOP3} speed up resident exhaustive search on real genomes 4.8--9.6$\times$ over packed row-major 16-bit and one-bucket-per-step kernels. They shift single-NVMe 20\,GB dense wall time by only $\approx 1\%$, because disk writes hide compute.
Two rows, the rank-0 MPI progress thread (1.50$\times$) and the SWAR encoder (1.84$\times$), measure fixes to our own earlier code, not design choices.
Table~\ref{tab:stage-references} checks each stage against its standalone microbenchmark or NCU reference.

\subsection{Multi-node scaling, regime map, and validation}
\label{sec:eval:scaling}

\textbf{Saturation and strong scaling.}
Figure~\ref{fig:grid-saturation} shows single-A100 saturation across corpus size.
8\,B/pair downloads reach 93--95\% of the 26\,GB/s \texttt{nvbandwidth}~\cite{nvbandwidth} reference at 25k--50k genomes and saturate single-GPU PCIe from 100k onward. With deltas off, comparison holds 84--87\% of integer-ALU peak from 25k onward (assuming H100's 70.2 ALU instructions/pair, as both builds hold 346 \texttt{LOP3}).
Across 24 A100s (Figure~\ref{fig:grid-strong}), resident strong scaling reaches 24.0$\times$ at 400k (19.1\,s on one A100 down to 0.80\,s, or 100\,Gpairs/s, on 24 A100s) and 23.5$\times$ at 100k.
On 8-GPU nodes, serialising downloads per PCIe root port sustains 103\,GB/s of aggregate D2H bandwidth, versus 47\,GB/s when all 8 GPUs transfer at once in \texttt{nvbandwidth}.

\textbf{Cluster end-to-end scaling and durable 400k output.}
In warm \texttt{/dev/null} runs (Figure~\ref{fig:grid-e2e}), 400k scales 2.7$\times$ across three nodes (84 to 31\,s, one GPU/node). At 100k on one node, host inflation keeps 1 and 8 GPUs flat (18\,s), whereas 24 A100s cut wall time to 6.5\,s.
On one A100 at 400k (Table~\ref{tab:optb-sparse}), writing 320\,GB dense output to local NVMe takes 331\,s warm against 86\,s discarded, sustaining 1.22\,GB/s.
Zero-suppressed sparse output shrinks volume 3$\times$ and more than halves warm runtime (2.1$\times$ faster, spanning 148--176\,s across six runs), while $m_{\min}=20$ graphs (6.7\% density) reach 2.7$\times$ (117--130\,s across four runs).
Warm ingest spans 60--89\,s and sets the repeat spread, while search and write vary under 1\%. Cold ingest reads Lustre in 93--107\,s.
Figure~\ref{fig:grid-e2e} runs untiled upstream SimdSketch (7,239\,s on one node at 400k), whereas our cache-tiled wrapper takes 152\,s on 128 cores (8.0$\times$ slower than one A100).

\begin{figure}[t]
    \centering
    \includegraphics[width=0.98\columnwidth]{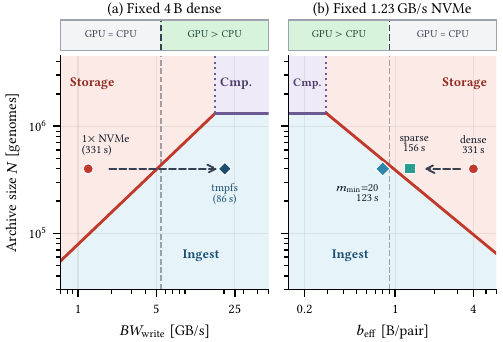}
    \caption{Regime map for one System~C A100 node ($t_g = 158\,\mu$s, GPU $4.18$ and CPU $1.37$\,Gpairs/s). Shaded regions name the GPU's largest stage, and the top bar marks where 128 EPYC cores tie the GPU in search (\texttt{GPU = CPU}) vs.\ fall behind (\texttt{GPU > CPU}, split at $BW_{\text{write}} = b_{\text{eff}} R_{\text{cmp}}^{\text{CPU}}$).}
    \label{fig:regime-map}
    \Description{Two-panel log-log regime map for one System C A100 node. Panel (a) plots write bandwidth versus archive size N for fixed 4 B dense output, showing ingest-, storage-, and compare-dominated regions, a dashed CPU saturation line at 5.47 GB/s, and measured 400k points for one NVMe drive (331 s) and 20 GB/s tmpfs (86 s). Panel (b) plots effective output bytes per pair versus N for a fixed 1.23 GB/s NVMe drive, showing a dashed CPU saturation line at 0.90 B/pair with measured 400k dense and sparse on the storage side and m20 crossing into ingest below the CPU limit.}
\end{figure}

\textbf{Regime map.}
Figure~\ref{fig:regime-map} instantiates Equations~\eqref{eq:pipeline-model} and \eqref{eq:crossover} for one System~C A100 node at warm CPU ingest ($t_g = 158\,\mu$s, 63\,s at 400k, 8.32\,GB/s) using 400k rates (GPU $R_{\text{cmp}} = 4.18$, up 5\% from 3.97 at 100k, and 128-core \texttt{cuDDL-CPU} $R_{\text{cmp}}^{\text{CPU}} = 1.37$\,Gpairs/s).
For 4\,B dense output, GPU search hides writes above 16.7\,GB/s ($N^{*}_{\text{cmp}} \approx 1.32\text{M}$), and CPU saturation splits storage at 5.47\,GB/s in~(a) and 0.90\,B/pair in~(b).
In~(a), one 1.23\,GB/s NVMe sits below 5.47\,GB/s ($N^{*} \approx 97\text{k}$), so 128 cores tie the A100, while eight-stream tmpfs (20.3\,GB/s) enters GPU compare-bound search (85.6 vs.\ 86.1\,s \texttt{/dev/null}).
In~(b), 1.30\,B sparse (156\,s) raises $N^{*}$ to 300k above 0.90\,B/pair, keeping 128 cores drive-bound, whereas 0.80\,B $m_{\min}=20$ (123\,s, still +43\,s over \texttt{/dev/null}) raises $N^{*}$ to 487k and crosses below 0.90\,B/pair, where 128 cores trail in Table~\ref{tab:cpu-gpu}.

\begin{figure}[t]
    \centering
    \includegraphics[width=0.94\columnwidth]{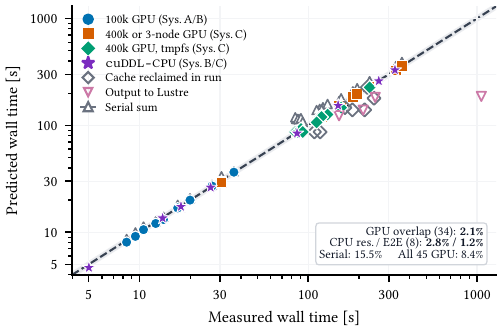}
    \caption{Predicted vs.\ measured wall time across 45 GPU workloads (84 runs) and eight \texttt{cuDDL-CPU} workloads (purple stars, Systems~B and C). Filled markers are cache-intact local runs, stems rise to $T_{\text{serial}}$, and whiskers span repeats.}
    \label{fig:pipeline-model}
    \Description{Log-log scatter plot of predicted versus measured wall time from 8 to 1,061 seconds across 45 workloads, with a diagonal identity line and shaded plus-or-minus 5 percent band. Blue circles show nine 100k workloads on Systems A and B, orange squares show 400k and three-node System C workloads on NVMe or /dev/null, and green diamonds show 400k System C workloads writing to tmpfs. These 34 filled markers lie along the diagonal, and vertical stems extend upward to open triangles for the serial sum. Seven hollow grey diamonds mark tmpfs workloads whose input cache was reclaimed, and four hollow pink triangles mark workloads writing to Lustre. Most hollow markers lie below the diagonal, one Lustre run far below it at 1,061 seconds measured. Overlap MAPE is 2.1 percent on the 34 filled workloads, against 15.5 percent for the serial sum, and 8.4 percent on all 45.}
\end{figure}

\begin{table}[t]
    \centering
    \scriptsize
    \renewcommand{\arraystretch}{0.96}
    \caption{Isolated model calibration rates from 100k runs and standalone storage tests (uniform GB/s for ingest).}
    \label{tab:calibration}
    \setlength{\tabcolsep}{0pt}
    \begin{tabular*}{\columnwidth}{@{\extracolsep{\fill}}lrrr@{}}
        \toprule
        \textbf{Calibration parameter} & \textbf{System~A} & \textbf{System~B} & \textbf{System~C} \\
        \midrule
        Setup $T_{\text{setup}}$ [s]$^{\dagger}$ & 0.28 & 0.13 & 3.39 \\
        Warm ingest [GB/s] & 16.89 & 19.59 & 8.32 \\
        Cold ingest [GB/s] & 10.93 & 5.43 & 5.47 \\
        GPU comparison, deltas [Gpairs/s]$^{\ddagger}$ & 10.8 & 7.20 & 3.97 \\
        PCIe or C2C D2H [GB/s] & 56.5 & 295 & 26.0 \\
        Durable write, \texttt{O\_DIRECT} \texttt{fsync} [GB/s] & 12.95 & 1.48 & 1.23 \\
        \midrule
        CPU comparison, deltas [Gpairs/s] & -- & 1.07 & 1.37 \\
        CPU warm ingest [GB/s] & -- & 9.77 & 7.64 \\
        \bottomrule
    \end{tabular*}
    \par\smallskip\raggedright\scriptsize
    $^{\dagger}$Three-node System~C setup is 1.52\,s. CPU listing is 0.03\,s (B) and 0.26\,s (C). $^{\ddagger}$Indexed $m_{\min}=20$ scales System~C's 1.07\,s 100k \texttt{/dev/null} search with $N^{2}$.
\end{table}

\begin{table}[t]
    \centering
    \scriptsize
    \renewcommand{\arraystretch}{0.96}
    \caption{Validation across 45 GPU workloads (84 runs) grouped by upfront validity predicates (Section~\ref{sec:model}) and cache state.}
    \label{tab:model-groups}
    \setlength{\tabcolsep}{0pt}
    \begin{tabular*}{\columnwidth}{@{\extracolsep{\fill}}lrrrr@{}}
        \toprule
        \textbf{Target and validity group} & \textbf{Workloads} & \textbf{Runs} & \textbf{Search MAPE} & \textbf{Total MAPE} \\
        \midrule
        100k calibration (Sys.~A, B, valid) & 9 & 21 & 12.5\% & 1.9\% \\
        Ext.\ NVMe durable (400k, valid) & 8 & 31 & 0.9\% & 1.3\% \\
        Ext.\ \texttt{/dev/null} (1, 3 nodes, valid) & 2 & 6 & 3.6\% & 2.6\% \\
        Ext.\ tmpfs interleaved (valid) & 4 & 4 & 3.1\% & 5.0\% \\
        \textbf{Upfront-valid extrapolated (Sys.~C)} & \textbf{14} & \textbf{41} & \textbf{1.9\%} & \textbf{2.5\%} \\
        \midrule
        Non-interleaved tmpfs (cache intact) & 11 & 11 & 7.1\% & 1.8\% \\
        Non-interleaved tmpfs (reclaimed) & 7 & 7 & 36.7\% & 20.7\% \\
        Lustre durable (shared FS) & 4 & 4 & 49.6\% & 40.7\% \\
        \midrule
        Ext.\ and all local cache-intact & 25 / 34 & 52 / 73 & 4.2 / 6.4\% & 2.2 / 2.1\% \\
        \textbf{All workloads (unfiltered)} & \textbf{45} & \textbf{84} & \textbf{15.0\%} & \textbf{8.4\%} \\
        \bottomrule
    \end{tabular*}
\end{table}

\textbf{Model validation.}
Figure~\ref{fig:pipeline-model} and Table~\ref{tab:model-groups} evaluate Equation~\eqref{eq:pipeline-model} across 45 GPU workloads (84 runs) using the isolated calibration rates in Table~\ref{tab:calibration}: nine 100k points on Systems~A and B, plus 36 extrapolated System~C workloads (34 at 400k, one 3-node, and one 200k Lustre run).
Extrapolating sparse and $m_{\min}=20$ output densities from the 100k October~2026 subset (about 1.30 and 0.80\,B/pair at both scales) leaves extrapolated MAPEs unchanged, though density differs by corpus (1.22 and 0.60\,B/pair on RefSeq~211) and must be sampled.

Grouped upfront by Section~\ref{sec:model}'s predicates (Table~\ref{tab:model-groups}), $T_{\text{overlap}}$ achieves \textbf{1.9\% search} and \textbf{2.5\% total MAPE} across the 14 extrapolated upfront-valid workloads (6.1\% and 2.3\% across all 23 upfront-valid).
Including the 11 non-interleaved tmpfs runs whose cache held gives \textbf{4.2\% search} and \textbf{2.2\% total MAPE} across 25 extrapolated workloads (6.4\% and 2.1\% across all 34 cache-intact workloads, with negative search bias because $\max$ is a lower bound).
Across those 34 workloads, $T_{\text{overlap}}$ outperforms three simpler baselines: a write-only model $T_{\text{setup}} + T_{\text{ingest}} + T_{\text{write}}$ (4.2\% total, 16.3\% search), the serial sum $T_{\text{serial}}$ (15.5\% total), and full ingest overlap (28.5\% total).
The gap widens on the 11 compare- or \texttt{/dev/null}-bound workloads, where the write-only baseline errs by 8.7\% total and 39\% in search against 2.3\% and 8.3\% for $T_{\text{overlap}}$.
Drive-bound phases on Systems~B and C stay within 2.2\% (0.9\% on 400k NVMe).
Where compute and writes balance, $\max$ underpredicts: System~A sparse and dense search phases are underpredicted by 40\% and 17\% because sparse output runs GPU compaction serially after comparison, and System~C compare-bound tmpfs phases run 7--15\% long as eight writers contend with D2H DMA for host memory bandwidth.
Single local runs err by $-14\%$ to $+3\%$ total, driven by warm ingest variance (up to 88\,s against 63\,s predicted).

All 11 major failures sit inside the 22 upfront-flagged workloads. On System~C's 16 NUMA nodes (128\,GiB each) under \texttt{zone\_reclaim\_mode=1}, \texttt{numactl --interleave=all} spreads the 846\,GB input and dense tmpfs output to 53\,GB/node and prevents reclaim on all four interleaved runs. First-touch allocation fails the memory check across all 18 non-interleaved tmpfs workloads (18.6\% search, 9.1\% total MAPE), including all seven reclaimed runs (logged per-NUMA in three and detected via cold follow-up ingest in four). The four Lustre runs fail the storage check, losing 19--35\% on three-file writes and 82\% on an eight-file write under shared cluster load. Unfiltered MAPE across all 45 workloads is 8.4\% total (15.0\% search).

\textbf{CPU pipeline validation.}
Applying Equation~\eqref{eq:pipeline-model} ($T_{\text{download}} = 0$) to \texttt{cuDDL-CPU} with Table~\ref{tab:calibration}'s isolated CPU rates matches Table~\ref{tab:cpu-gpu}'s four dense and sparse resident points within \textbf{2.8\% MAPE}, and its four warm end-to-end points within \textbf{1.2\% MAPE}.
Without fitted parameters, the model predicts every tie and GPU speedup in Table~\ref{tab:cpu-gpu}: on System~B sparse output it predicts a 1.13$\times$ resident and 1.64$\times$ end-to-end lead (measured 1.22$\times$ and 1.67$\times$), on System~B dense a resident tie and 1.31$\times$ end-to-end lead (measured 1.02$\times$ and 1.32$\times$), and on System~C ties within 2\% on both formats (measured 0.96--1.01$\times$).

\subsection{Provisioning guidelines and limitations}
\label{sec:eval:provisioning}

Equations~\eqref{eq:pipeline-model} and \eqref{eq:crossover} give two rules.
\textbf{(1) Size scratch to output format, not peak GPU throughput.} Writes stop adding time once $BW_{\text{write}} \ge B_{\text{out}} / T_{\text{compare}}(N, \theta)$ per A100: at 400k, 16.7\,GB/s dense, 5.4\,GB/s sparse, and 4.2\,GB/s for 64.3\,GB indexed $m_{\min}=20$ (15.2\,s \texttt{/dev/null} search vs.\ 20.2\,s exhaustive, as indexed rate rises from 4.68 to 5.27\,Gpairs/s). Below that threshold, writes add $\approx B_{\text{out}}/BW_{\text{write}} - T_{\text{compare}}(N, \theta)$.
\textbf{(2) Match inflation to host cores and interconnect.} Use host DNA-tuned \texttt{libdeflate} on 128-core EPYC and GH200, and GPU \texttt{nvCOMP} on fast-NVMe workstations.

\textbf{Limitations and scope.}
(1)~\emph{Serial ingest.} Streaming comparison behind ingest would overlap writes with inflation (267\,s dense, 99\,s sparse, 75\,s $m_{\min}=20$ on one A100 at 400k vs.\ 331, 156, 123\,s), favouring the GPU because an all-CPU pipeline splits cores.
(2)~\emph{Storage and asymmetric records.} B and C have one 1.2--1.5\,GB/s drive, Lustre misses 19--82\%, and A is burst-regime (550\,GiB SLC cache, RTX~5090 drops 30\% at 575\,W). Our 400k durable runs write symmetric WKID. Asymmetric counts fit in dense 4\,B/pair \texttt{ranked\_counts} (320\,GB), while sparse and thresholded outputs store WKID or 24\,B counts.
(3)~\emph{Bacteria-only defaults.} Eukaryotes, metagenomic bins, and sub-20\,kbp contigs need larger $B$, $(6, 10)$ exponents, or FracMinHash.

\section{Conclusion}
\label{sec:conclusion}

Evaluated from gzip FASTA to durable storage, \emph{cuDDL} gives practitioners three lessons on when a GPU shortens all-pairs genome comparison.
(1)~\textbf{Model overlap before optimising kernels.} A zero-parameter additive overlap model calibrated from isolated 100k and storage tests predicts both GPU and matched CPU pipelines accurately inside its upfront validity domain, while exposing shared filesystems and NUMA cache reclaim before a run starts. On dense single-NVMe output, kernel speedups shift wall time by only about 1\%.
(2)~\textbf{Shrink output before buying GPU time.} On a typical 1.2--1.5\,GB/s local NVMe drive, dense output lets a well-tuned CPU tie the GPU in search and write. Compact encodings such as zero-suppressed sparse bitmaps and thresholded graphs halve to nearly triple end-to-end throughput, and they determine whether a host CPU still saturates the drive or falls behind the GPU. Even when both fill the drive, faster GPU ingest can still win end to end on lower-core hosts.
(3)~\textbf{Bit-slice for compare-bound work.} Once fast scratch storage, compact output, or a persisted \texttt{.cuddl} file removes the I/O wall, vertical bit-slicing with an LSB-first borrow chain removes the MSB-first guard mask and brings comparison close to the integer-ALU ceiling. On an A100 node with fast storage, comparison overtakes ingest once archives pass roughly 1.3M genomes.

\bibliographystyle{ACM-Reference-Format}
\bibliography{bib-refs}
\end{document}